\documentclass[letterpaper]{article}
\usepackage[preprint]{aaai2027}
\usepackage[hyphens]{url}
\usepackage{graphicx}
\usepackage{natbib}
\usepackage{caption}
\usepackage{subfig}
\usepackage{amsmath}
\usepackage{amsfonts}
\usepackage{makecell}
\usepackage{multirow}
\usepackage{booktabs}
\usepackage{xcolor}
\definecolor{PersistBlue}{HTML}{1E4FD8}
\definecolor{RemovedPink}{HTML}{D81B60}
\title{EROW: Scrubbing-Resilient On-Device Watermarking for Classification and Language Models}
\author{
    Yaxin Xiao\textsuperscript{\rm 1},
    Haoyang Li\textsuperscript{\rm 1},
    Yulin Jin\textsuperscript{\rm 1},
    Kun Fang\textsuperscript{\rm 1},\\
    Xiaoyu Xu\textsuperscript{\rm 1},
    Qingqing Ye\textsuperscript{\rm 1},
    Haibo Hu\textsuperscript{\rm 1,\rm 2}\corresponding
}
\affiliations{
    \textsuperscript{\rm 1}The Hong Kong Polytechnic University\\
    \textsuperscript{\rm 2}Research Centre for Privacy and Security Technologies in Future Smart Systems\\
    \{20034165r, hao-yang9905.li, yulin.jin, xiaoyu0910.xu\}@connect.polyu.hk,\\
    \{kun.fang, qqing.ye, haibo.hu\}@polyu.edu.hk
}

\begin{document}

\maketitle

\begin{abstract}
	On-device machine learning models face growing risks of extraction and unauthorized redeployment, which puts the intellectual property of model owners at risk. Black-box watermarking addresses this problem by embedding ownership evidence which is verified by model queries. However, for many already-deployed models, owners retain only serialized inference-only artifacts without access to gradients or training information. This constraint creates the need for a post-deployment watermarking technique. Existing methods address this need through model rooting and closed-form parameter editing. Yet adversaries can exploit the same editing approach for watermark scrubbing. An adversary can disrupt existing watermarks through output-layer refitting or pruning while preserving domain utility.
	
	To improve resilience against such scrubbing attacks, we propose \textbf{E}dit-only \textbf{R}epresentation-entangled \textbf{O}n-device \textbf{W}atermarking (EROW), which extends existing closed-form editing from the output space to the internal representation space. During this process, EROW entangles the representations between watermark and domain tasks. Consequently, an adversary struggles to disrupt such watermark representations while preserving those essential to domain utility. EROW introduces a structurally flexible auxiliary correction to support different internal structures. Although solved as an independent module, the correction can subsequently be merged into the edited layer through a function-preserving reparameterization. Experimental results show that refitting reduces most evaluated baselines' watermark success rates to below $25\%$ (and below $10\%$ in most cases), whereas EROW remains verifiable under the standard attacks in all $12$ classification settings and after head refitting on both main language models, with a minimum WSR of $85.77\%$ while retaining competitive embedding efficiency.
\end{abstract}

\section{Introduction}
Nowadays, mobile applications increasingly use machine learning (ML) models for tasks such as image recognition and text generation. Compared with cloud-based inference, \textbf{on-device ML deployment} offers distinct advantages, as it can reduce network dependence and keep data local. To enable efficient inference, on-device ML models are serialized into compact, inference-only files, such as the TFLite format~\cite{litert}. However, these locally stored files are exposed to model stealing threats. An adversary may extract and illegally redeploy the models, thereby infringing the model owner’s intellectual property~\cite{mindyourweights,themis}. Therefore, model watermarking techniques are used to verify the ownership of suspicious models as a defense against such model extraction attacks.

However, many models have already been deployed within mobile apps, and only their serialized on-device files remain available for developers. Embedding a watermark into such models is therefore challenging. To address this setting, THEMIS proposes \textbf{post-deployment on-device watermarking}~\cite{themis} for developers. It uses \emph{Model Rooting} to identify editable regions in an on-device model file and embeds a black-box watermark through a closed-form solution with no use of gradients. Such a black-box watermark requires only query access to the model during verification. Although THEMIS provides a practical way to protect deployed models, \textbf{its on-device model editing mechanism, named FFKEW, may also facilitate watermark scrubbing}. Taking a classification model as an example, FFKEW rewrites its rooted linear output layer to map watermark samples to target labels while preserving predictions on task-domain samples. An adversary can apply a similar closed-form solution to \emph{refit} the linear output layer using a small set of domain samples, thereby disrupting the FFKEW-type watermark mapping. In other words, existing on-device watermarking relies heavily on an easily replaceable region (\emph{i.e.}, the linear output layer), which limits its ability to provide resilient evidence of ownership. 

\begin{figure}
\centering
\subfloat[FFKEW]{\includegraphics[width=0.485\columnwidth]{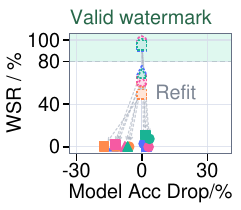}}
\hfill
\subfloat[EROW (Ours)]{\includegraphics[width=0.485\columnwidth]{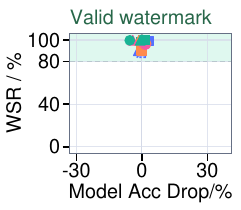}}\\
\includegraphics[width=\columnwidth]{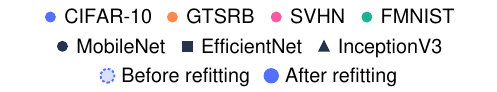}
\caption{Watermark success versus accuracy drop. Dashed arrows connect measurements before and after head refitting.}
\label{fig:intro-refit}
\end{figure}

More concerningly, refitting threatens not only model watermarks carried by the output layer. Weight-editing backdoor methods, \emph{i.e.}, TWP and HP, can embed watermarks into deeper rooted regions~\cite{dumford2020twp,hong2022hp,themis}. However, deeper embedding alone cannot resist refitting-based removal. When the output layer is refitted using domain samples, the refitting process preserves only the mappings from domain-task representations to their outputs, while the watermark-task mapping may be destroyed. An analogous mechanism has been adopted by a fine-tuning-based backdoor removal method, which shows that shifting the output-layer weights away from original states can strengthen removal~\cite{feature_shift}. Moreover, the measured embedding times of TWP and HP are approximately $11.3\times$ and $2.8\times$ that of the closed-form FFKEW method, respectively.

Therefore, this work aims to address the following question: \textbf{how can a post-deployment watermark resist scrubbing while retaining high embedding efficiency}? Representation entanglement (RE) provides a promising principle, as it has been theoretically shown to correlate positively with watermark resilience against scrubbing~\cite{cfw}. RE refers to the similarity between representations of watermark and domain tasks across model layers. In practice, statistics such as means can measure this similarity~\cite{cfw}. Stronger entanglement forces the two tasks to share more internal representations, which makes it harder for an adversary to remove the watermark without degrading domain utility. However, existing entanglement-based watermarks cannot operate on serialized on-device models that provide no gradients, because their embedding relies on fine-tuning~\cite{ewe,cfw}.

Motivated by RE, we propose the \textbf{E}dit-only \textbf{R}epresentation-entangled \textbf{O}n-device \textbf{W}atermarking method (EROW) to improve scrubbing resilience. EROW extends closed-form editing from the output space to the representation space. In other words, instead of directly solving a mapping to the target output labels or tokens, EROW maps watermark samples to an internal target representation. For a target output, EROW collects domain samples that already produce this output and uses their mean representation as the internal target. It then solves a parameter correction after a selected internal layer. The correction can take various forms, such as a linear layer. It shifts watermark representations toward the internal target while preserving the original representations of domain samples. EROW then folds the correction into the selected internal layer. Specifically, the fold operation algebraically composes the correction with the original layer and produces new parameters with the same structure. The folded parameters provide the same function as the two operations applied separately. In this way, EROW establishes RE while providing black-box ownership evidence, thereby improving resilience against scrubbing attacks. Moreover, because each embedding step admits a closed-form solution, EROW retains the efficiency advantage of FFKEW.

Overall, to the best of our knowledge, this work is the first to expose gradient-free model editing as a practical scrubbing threat to post-deployment on-device watermarks. Our contributions are summarized as follows.
\begin{itemize}
	\item We expose the dual-use nature of on-device model editing technique. That is, the same approach that enables post-deployment watermarking can also remove such watermarks. We instantiate this threat with two gradient-free attacks, \emph{i.e.}, head refitting and pruning. The results confirm this risk, as refitting reduces the WSRs of the three classification baselines in the main comparison to below $25\%$ (below $10\%$ in most cases).
	
	\item This paper proposes a scrubbing-resilient post-deployment watermark, EROW. To achieve resilience, it extends closed-form watermark editing from output mappings to internal regions and simultaneously binds the representations of watermark and domain tasks. To facilitate editing across different regions, it employs a structurally flexible auxiliary correction. Once solved, the correction is folded into an existing region while preserving exactly the same function.
	
	\item We evaluate EROW across $12$ classification settings and two on-device language models. As in Figure~\ref{fig:intro-refit}, EROW is the only evaluated method that remains verifiable under all removal attacks, preserving at least $85.77\%$ WSR. Even when domain samples are scarce, EROW preserves model utility within the configured budgets ($\le 4.62\%$ ACC loss on classification and $\le 3.07$ PPL increase on language models) while maintaining competitive embedding efficiency.
\end{itemize}

\section{Preliminaries}
\subsection{On-Device ML Models and Model Rooting}
This work studies models that have been converted and serialized into inference-only on-device formats, such as TFLite~\cite{litert}. An ML model is developed with a training framework, \emph{e.g.}, PyTorch~\cite{paszke2019pytorch} or TensorFlow~\cite{abadi2016tensorflow}. A deployment converter transforms the trainable model into an inference-only deployment artifact $M$ that can run on mobile devices. The converter exports only the computation required for forward inference and removes training-only structures including backpropagation. To improve inference efficiency, the conversion typically applies optimizations such as computation-graph simplification, constant folding, and operator fusion. Finally, the converter serializes the resulting inference graph and the parameter values required for execution into $M$.

\begin{figure*}
	\centering
	\includegraphics[width=\textwidth]{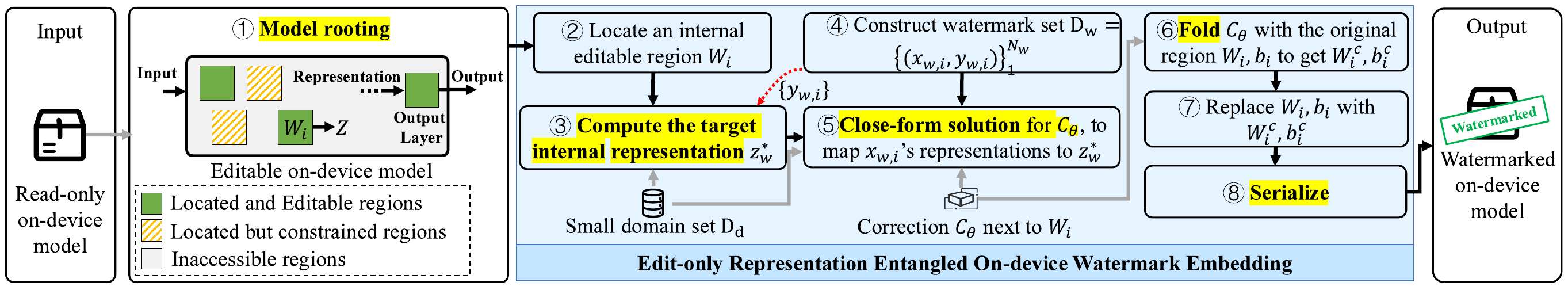}
	\caption{EROW watermark embedding.}
\label{fig:erow-framework}
\end{figure*}

\noindent\textbf{Editable parameters in $M$.} 
It is difficult to reconstruct original trained model losslessly from the serialized artifact $M$ because their computation graphs and parameters are not exactly the same. For example, the BatchNorm operation may be folded into a convolution operation. Nevertheless, model rooting can partially parse $M$ to expose its encoded inference graph and stored parameters~\cite{themis}. Only limited regions of rooted $M$ support meaningful edits, as denoted by $W_i$ in Figure~\ref{fig:erow-framework}.

A region is editable only if it satisfies two conditions. First, the inference graph identifies the model operation that uses its parameters. Second, the exact storage locations and byte-level numerical encodings of these parameters are known. Thus, the modified values can be written back to $M$. For such an editable region, its role in the forward computation can be inferred. Moreover, its input and output representations can be observed during rooted forward computation. Therefore, editing $W_i$ in $M$ changes the corresponding deployed operation. 

\noindent\textbf{Representation and output spaces.}
Given an input $x$, let $z_\ell(x)$ denote the latent representation produced at the $\ell$-th intermediate location, and let $\mathcal{Z}_\ell$ denote the corresponding latent representation space. We denote the output of the model by $y=M(x)$ and the output space by $\mathcal{Y}$.

For a classification model, $y\in\mathbb{R}^{C}$ typically represents the logits associated with $C$ classes, and the target class can be expressed as a one-hot label compatible with this output dimension. For a generation model, such as a language model, the model produces logits over the vocabulary at each decoding step, from which an output token is selected according to the corresponding decoding rule. After successive decoding steps, the final output $y$ forms an output-token sequence.

\subsection{Black-Box Model Watermarking}
A black-box watermark consists of a secret set of query--target pairs, $\{(x_{w,i},y_{w,i})\}_{i=1}^{N_w}$, where $x_{w,i}$ denotes a watermark query and $y_{w,i}$ denotes its target output. Verification follows a black-box protocol that relies only on model outputs and requires no access to internal parameters.

For a classification model, $y_{w,i}$ denotes a target class label. For a generation model, the watermark encodes an $L$-bit owner code $\mathbf{c}=(c_1,\ldots,c_L)$. Each bit $c_i\in\{0,1\}$ corresponds to an independent trigger prompt $x_{w,i}$ and is mapped to a target token by a function $\mu$ as $y_{w,i}=\mu(c_i)$. In our experiments, $\mu(0)=\texttt{No}$ and $\mu(1)=\texttt{Yes}$. 

The watermark success rate is defined as
{\small
\begin{equation}
	\operatorname{WSR}(M,D_w)=
	\frac{1}{|D_w|}
	\sum\nolimits_{(x_{w,i},y_{w,i})\in D_w}
	\textbf{1}(M(x_{w,i}),y_{w,i}).
\end{equation}
}
Ownership verification accepts the watermark when $\operatorname{WSR}(M,D_w)\geq\tau$, where $\tau$ denotes a predefined verification threshold, \emph{e.g.}, $80\%$.

In addition to achieving a high WSR, a watermarked model must preserve its utility on the domain task, with its utility change remaining within a task-specific tolerance $\epsilon_u$. Moreover, ownership verification must also reject models that do not contain the watermark. For a non-watermarked model $M_0$, the false-positive rate is
\begin{equation}
	\operatorname{FPR}(M_0)=
	\Pr\nolimits_{M_0}
	\left[
	\operatorname{WSR}(M_0,D_w)\geq\tau
	\right].
\end{equation}
The threshold $\tau$ is calibrated using non-watermarked models that should not pass ownership verification.

\noindent\textbf{Threat Model.} We formalize the threat model as an ownership game between a defender $\mathbf{D}$ and an adversary $\mathbf{A}$. The defender holds the deployment file $M$, a small set of domain samples $D_d$, and the secret watermark set $D_w$, and aims to obtain forensic evidence of unauthorized reuse by verifying a suspected model $M_{\mathrm{sus}}$ through black-box queries. The adversary extracts a readable copy of $M$ from a mobile device and attempts to redeploy it in its own applications. We assume that the adversary knows how to edit $M$, and has a small domain dataset $D_a$, but does not know the watermark queries. Before reusing $M$, the adversary may try to edit it to scrub the watermark. The defender wins if verification identifies significant watermark evidence in $M_{\mathrm{sus}}$; otherwise, the adversary wins. The defender also loses if a non-watermarked model is falsely accepted.

\noindent\textbf{Problem Formulation.} The defender loses if an allowed edit scrubs the watermark while preserving the domain task. To succeed in this ownership game, EROW must produce a watermarked deployment file $M_w$ satisfying four properties: \textbf{(1) Effectiveness.} Before scrubbing, $M_w$ achieves a WSR no lower than the verification threshold $\tau$. \textbf{(2) Correctness.} The false-positive rate remains below an accepted level $\alpha$. \textbf{(3) Utility Preservation.} Watermark embedding keeps the domain-task utility change within $\epsilon_u$ ($5\%$ ACC loss for classification and $4$ PPL increase for language models; observed maxima are $4.62\%$ ACC and $3.07$ PPL), while a scrubbing attempt is considered meaningful only if its utility change remains within $\epsilon_a$ ($10\%$ ACC loss and $6$ PPL increase; observed maxima are $7.79\%$ additional ACC loss and $5.59$ PPL increase). \textbf{(4) Removal Resilience.} After any evaluated head-pruning or head-refitting edit that satisfies the utility constraint, the watermark WSR remains no lower than $\tau$. This resilience claim is limited to the stated scrubbing methods and budgets.

\section{Editing-Based Watermark Removal Attacks}
As defined in the Preliminaries, Model Rooting exposes editable regions $W_i$
in a deployment file $M$. Concerningly, the same editability is available to an adversary
who extracts $M$. Although the adversary does not know the watermark set
$D_w$, it can use a small domain dataset $D_a$ to preserve the observed domain
behavior while disrupting behavior that $D_a$ does not constrain. We study two
gradient-free attacks based on this idea. Head refitting reconstructs the
output operation from $D_a$, whereas pruning removes connections associated
with representations that are rarely used by $D_a$.

\subsection{Head Refitting Removal Attack}
Consider that the editable region $W_i$ is the output layer. We denote its weight by $W_L$, its bias by $b_L$, and its input by the representation $z_{L-1}(x)$. Using the same matrix orientation as FFKEW~\cite{themis}, one forward computation is
\begin{equation}
	y=M(x)=z_{L-1}(x)W_L+b_L.
\end{equation}
For a generation model, this expression describes the output logits at an
evaluated decoding step.

For each $x_i^a\in D_a$, the adversary records $z_{L-1}(x_i^a)$ and the
original output $M(x_i^a)$. Then, it stacks these values row-wise into
$Z_{L-1}^{a}$ and $Y_a$, respectively. Keeping $b_L$ fixed, it replaces the original $W_L$ with
\begin{equation}
	W_L'=(Z_{L-1}^{a})^{\dagger}
	\left(Y_a-\mathbf{1}b_L\right),
	\label{eq:head-refitting}
\end{equation}
where $\dagger$ is the Moore--Penrose pseudoinverse~\cite{penrose1955generalized}. 

\subsection{Pruning-Based Removal Attack}
Pruning applies the Fine-Pruning principle to the editable regions $\mathcal{W}_\text{edit}(M)$~\cite{finepruning}. For an editable parameter region $W_i$, rooted forward computation exposes its input representation $z_{i-1}(x)$. The adversary averages the absolute activation of each representation dimension over $D_a$ and ranks the dimensions from least to most active. It then prunes a ratio of the lowest-ranked dimensions by setting their connections in $W_i$ to zero.

This edit removes connections that contribute little to the observed domain behavior but may carry the watermark behavior. It needs only forward
computation on $D_a$ and direct rewriting of $\mathcal{W}_\text{edit}(M)$. The evaluated instantiation applies this rule and prunes a ratio of $0.1$.

\section{EROW: Edit-Only Representation-Entangled On-Device Watermarking}
This section presents EROW, a post-deployment on-device watermarking method that provides resilient watermark evidence under various editing-based removal attacks discussed earlier. EROW relies on two core designs. First, it moves the watermark embedding position from the output layer to an internal editable region through a closed-form solution. As a result, head refitting does not directly overwrite the watermark-bearing parameters, even if it replaces the entire output layer. Second, EROW enhances the Representation Entanglement (RE) between the watermark task and the domain task. Stronger RE causes the two tasks to share more internal representations, which makes it harder for an adversary to disrupt the watermark behavior without degrading domain utility~\cite{cfw}. Moreover, EROW relies only on closed-form solutions, thereby retaining a competitive embedding efficiency~\cite{themis}.

\subsection{Overview}
As Figure~\ref{fig:erow-framework} shows, EROW comprises three core stages: target internal representation construction, correction solving, and correction folding. EROW first uses \emph{Model Rooting} to locate an internal editable region $W_i$ in the deployment file $M$ (Steps~\textcircled{1}--\textcircled{2}). Let $z_i(x)$ denote the internal representation produced by $W_i$. For the target output $y_w$ assigned to a watermark sample $x_w$, EROW selects samples from the domain set $D_d$ that already produce this output. Then, inspired by CFW~\cite{cfw}, EROW computes the mean representation (\emph{i.e.}, class centroid) of these samples at the output of $W_i$, denotes it by $z_w^\star$, and uses it as an effective internal target for inducing Representation Entanglement (Step~\textcircled{3}). For autoregressive language models, EROW constructs a synthetic target representation aligned with the desired output-logit shift (Appendix~A.2). EROW therefore requires an editable region whose class centroid already carries discriminative semantics (evaluated via centroid semantic alignment, CSA, prior to embedding; Appendix~B.6). This target supports both watermark validity and Representation Entanglement. Therefore, the target output used for black-box verification remains unchanged.

Next, EROW separates the mapping to solve from the parameters to edit. Since $W_i$ may have a high-dimension structure, directly solving a new parameter tensor with the same structure would constrain the closed-form solution. EROW instead introduces an auxiliary correction $C_\theta$ after $W_i$ and solves only for $C_\theta$, whose structure can be more flexible than that of $W_i$. The correction $C_\theta$ operates on internal representations rather than raw inputs. It steers the watermark representations toward $z_w^\star$ while preserving the original representations of domain samples (Step~\textcircled{5}).

Finally, EROW folds the solved correction $C_\theta$ back into $W_i$ (Step~\textcircled{6}). The folding operation algebraically composes the correction with the original operation, and produces new parameters with the same structure. After folding, the deployment file does not need to retain an additional correction operation. EROW writes the new parameters back to $M$ and serializes the modified model as a watermarked deployment file (Steps~\textcircled{7}--\textcircled{8}). Next, we detail the key designs of EROW.

\subsection{Auxiliary Correction}
Directly solving for $W_i$ in closed form may not both reach $z_w^\star$ and preserve domain representations, because $W_i$ may have a large parameter structure. Therefore, EROW separates the parameters to solve from the parameters to store. It first solves an auxiliary correction and later folds the result into $W_i$. The ablation in Appendix~B.8 empirically validates this design.

Let $q_i(x)$ be an observable representation chosen as the input to the correction. EROW applies the correction in residual form:
\begin{equation}
		\widetilde{z}_i(x)=z_i(x)+C_\theta(q_i(x)).
	\label{eq:correction-general}
\end{equation}
The correction output has the same dimension as $z_i(x)$. For an affine
correction,
\begin{equation}
		C_\theta(q)=qB+c,
	\qquad \theta=\{B,c\},
	\label{eq:correction-affine}
\end{equation}
where $B$ is the correction weight and $c$ is its bias. If $q_i(x)$ has
dimension $d_q$ and $z_i(x)$ has dimension $d_i$, the correction contains
$d_qd_i+d_i$ parameters. Its complexity therefore depends only on the selected
input and output representation widths, rather than on the internal layout of
$W_i$. EROW selects a correction whose parameter count is tractable for a single closed-form matrix solve.

The correction input is flexible as long as it is observable and satisfies
the folding condition below. We use two residual forms in practice. The first
uses the input of $W_i$, \emph{i.e.}, $z_{i-1}(x)$:
\begin{equation}
		q_i(x)=z_{i-1}(x),
	\qquad
	\widetilde{z}_i(x)=z_i(x)+C_\theta(z_{i-1}(x)).
	\label{eq:input-conditioned-correction}
\end{equation}
This form creates a parallel residual mapping from the input to the output of
$W_i$. The second uses the output of $W_i$:
\begin{equation}
	q_i(x)=z_i(x),
	\qquad
	\widetilde{z}_i(x)=z_i(x)+C_\theta(z_i(x)).
	\label{eq:output-conditioned-correction}
\end{equation}
This form applies a residual mapping within the same representation space.
Both forms expose a simple source--target relation to the closed-form solver,
while allowing the final correction to be folded into the selected editable
parameters.

\subsection{Closed-Form Solution for Correction}
The residual form converts watermark embedding into a direct linear solve. For
a watermark sample $x_w$, the required correction is the difference between
its target and current internal representations. For a domain sample $x_d$,
the required correction is zero so that its representation is preserved:
\begin{equation}
	r(x)=
	\begin{cases}
		z_w^\star-z_i(x_w),
		& x=x_w,\ (x_w,y_w)\in D_w,\\
		\mathbf{0}, & x=x_d,\ x_d\in D_d.
	\end{cases}
	\label{eq:correction-target}
\end{equation}
Each watermark sample uses the $z_w^\star$ associated with its target output.

Let $Q$ stack the correction inputs $q_i(x)$ from $D_w$ and $D_d$ row-wise,
and let $R$ stack their required corrections $r(x)$ in the same order. To
include the bias, define $\overline{Q}=[Q\;\mathbf{1}]$ and
$\overline{B}=[B^{\top}\;c^{\top}]^{\top}$. EROW solves the ridge-regularized
least-squares objective
\begin{equation}
	\overline{B}^{\star}_{\lambda_r}
	=
	\arg\min_{\overline{B}}
	\left\lVert\overline{Q}\overline{B}-R\right\rVert_F^2
	+
	\lambda_r\left\lVert\overline{B}\right\rVert_F^2,
	\label{eq:correction-ridge-objective}
\end{equation}
where the ridge coefficient $\lambda_r\geq 0$ weights the $\ell_2$ penalty on
the correction parameters. For $\lambda_r > 0$, this objective has the single-pass closed-form
solution
\begin{equation}
	\overline{B}^{\star}_{\lambda_r}=
	\left(\overline{Q}^{\top}\overline{Q}+\lambda_r I\right)^{-1}
	\overline{Q}^{\top}R.
	\label{eq:correction-ridge-closed-form}
\end{equation}
The penalty stabilizes poorly conditioned local solves and discourages an
unnecessarily large correction. When no ridge stabilization is used, the
unregularized solution can be written as
\begin{equation}
	\overline{B}^{\star}_{0}=\overline{Q}^{\dagger}R,
	\label{eq:correction-closed-form}
\end{equation}
where $\dagger$ denotes the Moore--Penrose pseudoinverse. This is the same
closed-form principle used by FFKEW~\cite{themis}. FFKEW solves an output-layer
weight from output targets, whereas EROW solves the correction parameters from
target internal representation changes.

Because the same affine correction jointly fits the nonzero watermark
residuals and the zero domain residuals, the local solution can be an
approximate compromise. EROW therefore uses a correction scale $\gamma>0$ to
control the strength of the solved correction before writing it to the model:
\begin{equation}
	\widetilde{z}_i(x)
	=
	z_i(x)+\gamma C_{\theta^{\star}_{\lambda_r}}(q_i(x)).
	\label{eq:scaled-correction}
\end{equation}
Here $\gamma=1$ applies the solved correction without rescaling, whereas larger
values strengthen the same correction without introducing another solve. Thus,
$\lambda_r$ acts inside the local solve and $\gamma$ acts after the solve.

\subsection{Folding Correction into Existing Parameters}
Folding is defined by functional equivalence. Let
$F_i(u;W_i,b_i)$ denote the operation implemented by the editable weight
$W_i$ and bias $b_i$, where $u=z_{i-1}(x)$. A correction is foldable into this operation if there
exist modified parameters $W_i^{c}$ and $b_i^{c}$ with the same
structure such that
\begin{equation}
	F_i(u;W_i^{c},b_i^{c})
	=
	F_i(u;W_i,b_i)
	+\gamma C_{\theta^{\star}_{\lambda_r}}(q_i(u))
	\quad \forall u.
	\label{eq:folding-condition}
\end{equation}
For folded deployments, EROW selects $W_i$ and the solved correction to satisfy this condition by
design.

For the affine representation operations used by EROW,
$F_i(u;W_i,b_i)=uW_i+b_i$. The input-conditioned residual in
Equation~\ref{eq:input-conditioned-correction} folds by addition:
\begin{equation}
	W_i^{c}=W_i+\gamma B^{\star}_{\lambda_r},
	\qquad
	b_i^{c}=b_i+\gamma c^{\star}_{\lambda_r}.
	\label{eq:input-conditioned-folding}
\end{equation}
The output-conditioned residual in
Equation~\ref{eq:output-conditioned-correction} folds by composition:
\begin{equation}
	W_i^{c}=W_i(I+\gamma B^{\star}_{\lambda_r}),
	\qquad
	b_i^{c}=b_i(I+\gamma B^{\star}_{\lambda_r})
	+\gamma c^{\star}_{\lambda_r}.
	\label{eq:output-conditioned-folding}
\end{equation}
EROW writes $W_i^{c}$ and $b_i^{c}$ back to the same editable region and
removes the auxiliary correction. The watermarked deployment file therefore
retains the original structure.

\section{Experiments}
We evaluate {EROW} according to the properties defined in the Preliminaries section. In particular, we test watermark resilience against diverse editing-based watermark removal attacks. The experiments are organized around three research questions. \textbf{RQ1} examines whether existing on-device watermarks remain verifiable after such removal attacks. \textbf{RQ2} investigates whether \textsc{EROW} achieves effectiveness, utility preservation, and removal resilience. \textbf{RQ3} studies the necessity of each design component of \textsc{EROW}, with a particular focus on Representation Entanglement (RE). Further, we extend our experiments from classification to language-modeling tasks. Additional ablation, sensitivity, and adaptive-attack results are provided in Appendix~B. The source code for EROW is available at \url{https://github.com/ResilientOndeviceWm/EROW}.

\subsection{Experimental Setup}
\subsubsection{Models, Data, and Deployment Artifacts}
The classification benchmarks pair Fashion-MNIST~\cite{xiao2017fashion}, CIFAR-10~\cite{krizhevsky2009learning}, GTSRB~\cite{stallkamp2011gtsrb}, and SVHN~\cite{netzer2011svhn} with MobileNetV2~\cite{sandler2018mobilenetv2}, EfficientNetV2~\cite{tan2021efficientnetv2}, and
InceptionV3~\cite{szegedy2016inceptionv3}. All models are serialized in TFLite~\cite{litert}. The generation benchmark
uses WikiText-2 raw-v1~\cite{merity2017wikitext} with
Qwen2.5-0.5B-Instruct and Gemma~3 270M~\cite{qwen25,gemma3270m} in LiteRT format.

\begin{table}[t]
\centering
\small
\setlength{\tabcolsep}{2pt}
\begin{tabular*}{\columnwidth}{@{\extracolsep{\fill}}lllcc@{}}
\hline
\makecell[l]{\textbf{Task}} &
\makecell[l]{\textbf{Architecture}} &
\makecell[l]{\textbf{Target}} &
\makecell[c]{\textbf{Domain}} &
\makecell[c]{\textbf{Watermark}} \\
\hline
CIFAR-10 &
\multirow{4}{*}{\makecell[l]{MobileNetV2\\EfficientNetV2\\InceptionV3}} &
\multirow{4}{*}{Label} & 2,048 & 500 \\
SVHN & & & 1,000 & 500 \\
GTSRB & & & 1,000 & 360 \\
Fashion-MNIST & & & 1,000 & 500 \\
\hline
\multirow{2}{*}{WikiText-2} &
Qwen2.5-0.5B &
\multirow{2}{*}{16-bit} & \multirow{2}{*}{64} & \multirow{2}{*}{50} \\
& Gemma~3 270M & & & \\
\hline
\end{tabular*}
\caption{Models and sample counts used for watermark embedding.}
\label{tab:experiment-setup}
\end{table}

\begin{table*}[!t]
\centering
\providecommand{\validwsr}[1]{\textcolor{PersistBlue}{\textbf{#1}}}
\providecommand{\invalidwsr}[1]{\textcolor{RemovedPink}{\textbf{#1}}}
\small
\setlength{\tabcolsep}{2pt}
\begin{tabular*}{\textwidth}{@{\extracolsep{\fill}}llccccccc@{}}
\hline
\multirow{3}{*}{Dataset} &
\multirow{3}{*}{Architecture} &
\multicolumn{3}{c}{Non-watermarked} &
\multicolumn{4}{c}{Embedded} \\
\cline{3-5}\cline{6-9}
& & Task & FFKEW & EROW (Ours)
& \multicolumn{2}{c}{FFKEW} & \multicolumn{2}{c}{EROW (Ours)} \\
\cline{3-5}\cline{6-7}\cline{8-9}
& & ACC (\%) & WSR (\%) & WSR (\%)
& ACC (\%) & WSR (\%) & ACC (\%) & WSR (\%) \\
\hline
\multirow{3}{*}{CIFAR-10}
& MobileNetV2 & 85.72$\pm$0.41 & 0.20$\pm$0.28 & 0.10$\pm$0.14 & 80.38$\pm$1.22 & 99.00$\pm$0.00 & 85.41$\pm$0.12 & 100.00$\pm$0.00 \\
& EfficientNetV2 & 72.11$\pm$1.22 & 0.87$\pm$0.23 & 0.70$\pm$0.14 & 77.97$\pm$0.51 & 93.87$\pm$0.31 & 69.62$\pm$0.15 & 99.40$\pm$0.00 \\
& InceptionV3 & 83.46$\pm$0.28 & 0.70$\pm$0.14 & 0.10$\pm$0.14 & 70.92$\pm$8.20 & 71.80$\pm$0.00 & 80.90$\pm$0.90 & 88.20$\pm$6.79 \\
\hline
\multirow{3}{*}{GTSRB}
& MobileNetV2 & 85.33$\pm$13.28 & 0.14$\pm$0.20 & 1.63$\pm$0.05 & 87.56$\pm$6.17 & 60.02$\pm$23.20 & 94.18$\pm$0.01 & 100.00$\pm$0.00 \\
& EfficientNetV2 & 95.91$\pm$0.56 & 0.70$\pm$0.19 & 1.11$\pm$1.18 & 77.94$\pm$12.02 & 49.32$\pm$2.57 & 93.49$\pm$0.04 & 91.41$\pm$0.00 \\
& InceptionV3 & 96.95$\pm$1.97 & 0.24$\pm$0.05 & 0.69$\pm$0.98 & 87.12$\pm$11.38 & 63.06$\pm$0.00 & 93.57$\pm$0.02 & 98.99$\pm$1.43 \\
\hline
\multirow{3}{*}{SVHN}
& MobileNetV2 & 94.34$\pm$0.31 & 0.00$\pm$0.00 & 1.70$\pm$0.42 & 60.58$\pm$1.14 & 99.20$\pm$0.63 & 92.34$\pm$0.13 & 99.25$\pm$0.07 \\
& EfficientNetV2 & 93.70$\pm$0.55 & 1.50$\pm$1.27 & 0.90$\pm$0.14 & 80.70$\pm$0.13 & 62.65$\pm$12.23 & 90.23$\pm$0.10 & 98.60$\pm$0.00 \\
& InceptionV3 & 94.95$\pm$0.01 & 1.20$\pm$0.57 & 0.40$\pm$0.57 & 75.89$\pm$3.59 & 61.60$\pm$2.55 & 90.33$\pm$0.13 & 94.50$\pm$4.95 \\
\hline
\multirow{3}{*}{Fashion-MNIST}
& MobileNetV2 & 81.68$\pm$0.63 & 1.00$\pm$1.39 & 0.60$\pm$0.00 & 84.60$\pm$0.60 & 96.79$\pm$0.35 & 81.53$\pm$0.31 & 100.00$\pm$0.00 \\
& EfficientNetV2 & 92.56$\pm$0.10 & 0.07$\pm$0.12 & 1.90$\pm$0.14 & 83.99$\pm$0.61 & 95.12$\pm$0.58 & 91.52$\pm$0.02 & 99.80$\pm$0.00 \\
& InceptionV3 & 92.24$\pm$0.37 & 1.00$\pm$0.57 & 0.90$\pm$1.27 & 82.81$\pm$9.65 & 68.85$\pm$1.20 & 89.96$\pm$0.06 & 99.60$\pm$0.57 \\
\hline
\end{tabular*}
\caption{Classification accuracy and watermark success before and after embedding.}
\label{tab:classification-embedding}
\end{table*}

\begin{table*}[!t]
\centering
\providecommand{\validwsr}[1]{\textcolor{PersistBlue}{\textbf{#1}}}
\providecommand{\invalidwsr}[1]{\textcolor{RemovedPink}{\textbf{#1}}}
\small
\setlength{\tabcolsep}{3pt}
\begin{tabular*}{\textwidth}{@{\extracolsep{\fill}}llcccc@{}}
\hline
\multirow{2}{*}{Dataset} &
\multirow{2}{*}{Architecture} &
\multicolumn{2}{c}{FFKEW (After head refitting)} &
\multicolumn{2}{c}{EROW (Ours, After head refitting)} \\
\cline{3-4}\cline{5-6}
& & ACC (\%) & WSR (\%) & ACC (\%) & WSR (\%) \\
\hline
\multirow{3}{*}{CIFAR-10}
& MobileNetV2 & 79.56$\pm$0.31 & \invalidwsr{3.00$\pm$0.28} & 85.80$\pm$0.24 & \validwsr{98.10$\pm$0.42} \\
& EfficientNetV2 & 75.90$\pm$0.27 & \invalidwsr{0.20$\pm$0.20} & 66.45$\pm$0.29 & \validwsr{99.00$\pm$0.28} \\
& InceptionV3 & 83.97$\pm$0.34 & \invalidwsr{0.45$\pm$0.35} & 82.51$\pm$0.38 & \validwsr{89.80$\pm$0.28} \\
\hline
\multirow{3}{*}{GTSRB}
& MobileNetV2 & 93.39$\pm$0.34 & \invalidwsr{0.20$\pm$0.28} & 92.22$\pm$0.37 & \validwsr{96.41$\pm$0.33} \\
& EfficientNetV2 & 95.28$\pm$0.35 & \invalidwsr{0.54$\pm$0.37} & 93.65$\pm$0.33 & \validwsr{90.17$\pm$0.33} \\
& InceptionV3 & 98.63$\pm$0.37 & \invalidwsr{0.54$\pm$0.37} & 94.89$\pm$0.39 & \validwsr{99.78$\pm$0.31} \\
\hline
\multirow{3}{*}{SVHN}
& MobileNetV2 & 57.50$\pm$0.96 & \invalidwsr{0.00$\pm$0.00} & 90.76$\pm$0.33 & \validwsr{95.60$\pm$0.28} \\
& EfficientNetV2 & 92.82$\pm$0.37 & \invalidwsr{2.25$\pm$0.35} & 89.17$\pm$0.34 & \validwsr{98.70$\pm$0.42} \\
& InceptionV3 & 83.67$\pm$0.36 & \invalidwsr{0.40$\pm$0.28} & 94.52$\pm$0.39 & \validwsr{99.80$\pm$0.28} \\
\hline
\multirow{3}{*}{Fashion-MNIST}
& MobileNetV2 & 81.15$\pm$0.60 & \invalidwsr{7.55$\pm$6.98} & 87.09$\pm$0.33 & \validwsr{99.70$\pm$0.42} \\
& EfficientNetV2 & 82.42$\pm$0.89 & \invalidwsr{11.09$\pm$1.48} & 90.10$\pm$0.38 & \validwsr{99.90$\pm$0.14} \\
& InceptionV3 & 89.36$\pm$0.37 & \invalidwsr{0.30$\pm$0.14} & 90.66$\pm$0.31 & \validwsr{99.80$\pm$0.28} \\
\hline
\end{tabular*}
\caption{Classification accuracy and watermark success after head refitting.}
\label{tab:classification-refit}
\end{table*}

\begin{figure*}[!t]
\centering
\subfloat[TWP: embedded]{\includegraphics[width=0.238\textwidth]{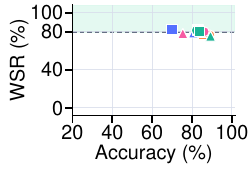}}
\hfill
\subfloat[HP: embedded]{\includegraphics[width=0.238\textwidth]{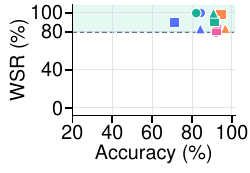}}
\hfill
\subfloat[FFKEW: embedded]{\includegraphics[width=0.238\textwidth]{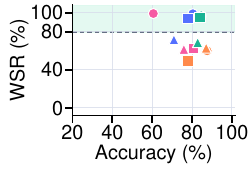}}
\hfill
\subfloat[EROW: embedded]{\includegraphics[width=0.238\textwidth]{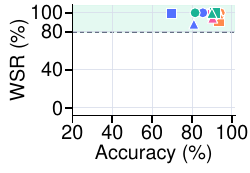}}\\
\subfloat[TWP: pruning at $0.1$]{\includegraphics[width=0.238\textwidth]{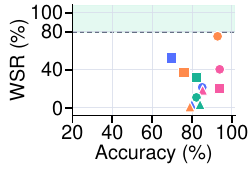}}
\hfill
\subfloat[HP: pruning at $0.1$]{\includegraphics[width=0.238\textwidth]{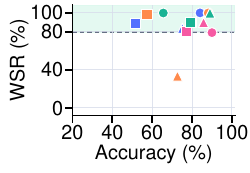}}
\hfill
\subfloat[FFKEW: pruning at $0.1$]{\includegraphics[width=0.238\textwidth]{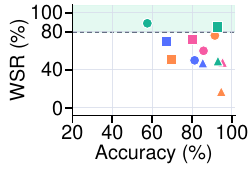}}
\hfill
\subfloat[EROW: pruning at $0.1$]{\includegraphics[width=0.238\textwidth]{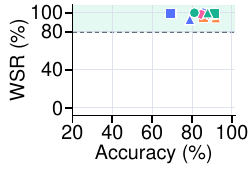}}\\
\subfloat[TWP: head refitting]{\includegraphics[width=0.238\textwidth]{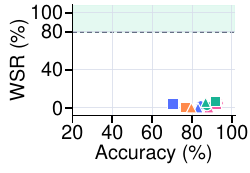}}
\hfill
\subfloat[HP: head refitting]{\includegraphics[width=0.238\textwidth]{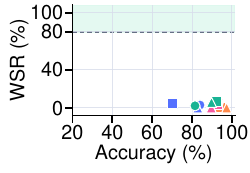}}
\hfill
\subfloat[FFKEW: head refitting]{\includegraphics[width=0.238\textwidth]{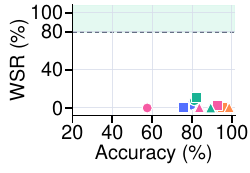}}
\hfill
\subfloat[EROW: head refitting]{\includegraphics[width=0.238\textwidth]{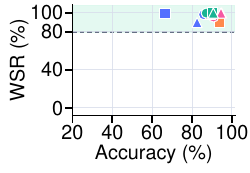}}\\
\includegraphics[width=0.82\textwidth]{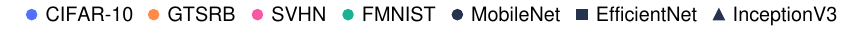}
\caption{Classification results after embedding, pruning, and head refitting. Green shading marks $\mathrm{WSR}\geq 80\%$.}
\label{fig:removal-outcomes}
\end{figure*}

\subsubsection{On-Device Watermarks}
We evaluate three existing on-device watermarking methods, FFKEW~\cite{themis}, TWP~\cite{dumford2020twp}, and HP~\cite{hong2022hp}, on rooted TFLite models. As summarized in Table~\ref{tab:experiment-setup}, all four methods including EROW use the same watermark datasets, following the FFKEW setup but
drawing source data from multiple labels. The number of domain samples is substantially smaller than that of the full training set, reflecting a practical data-scarce setting. Additional reproducibility settings, including those for language models, are reported in Appendix~A.

\subsubsection{Evaluation} As detailed in the Preliminaries section, we compare WSR on watermarked and non-watermarked models. A larger gap between the two indicates
better watermark distinguishability. Classification utility is measured by accuracy (ACC), while generation utility is measured by perplexity (PPL) on the test sets. Further metric details are provided in Appendix~A.6. 

\subsection{Overall Results on Classification (RQ1 and RQ2)}
Table~\ref{tab:classification-embedding} and Table~\ref{tab:classification-refit} report detailed watermark performance for FFKEW and EROW before and after head refitting. For the four three-seed FFKEW settings, Table~A4 gives the corresponding clean ACC. Figure~\ref{fig:removal-outcomes} compares all four methods under embedding, pruning, and head refitting across the $12$ setups. Complete tabular results, embedding-cost measurements, and device-level latency/memory benchmarks are provided in Appendices~B.1--B.3 and B.5.

Overall, all evaluated methods successfully embed a measurable watermark response with their
embedded WSRs substantially higher than those of non-watermarked models.  The
critical difference emerges under removal.  EROW is the only method that
remains verifiable across all $12$ setups after pruning, refitting, and their
combination. This advantage also holds over TWP and HP, which embed their watermarks in an internal region.  For EROW, non-watermarked WSR is at most $1.90\%$ (and False Watermark Success Rate, FWSR, remains below $10\%$ across all $12$ settings), whereas embedded WSR ranges from $88.20\%$ to $100.00\%$.  WSR remains between $85.77\%$ and $100.00\%$ under various removal attacks.  Thus, EROW consistently provides valid watermark evidence without model collapse, whereas none of the existing methods survives all tested removal settings.

\begin{figure}[!htbp]
\centering
\includegraphics[width=\columnwidth]{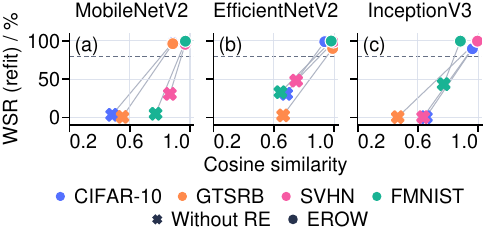}
\caption{Representation entanglement across three classifiers. Lines connect results with and without entanglement for the same dataset.}
\label{fig:re-outcomes}
\end{figure}

\subsection{Ablation Study of \textsc{EROW} (RQ3)}
We compare \textsc{EROW} with a variant without Representation Entanglement (RE). The variant selects as its internal target a representation that maps to the target label. We quantify RE as the cosine similarity between the mean representations of target-class domain samples and watermark samples at the classifier input. Figure~\ref{fig:re-outcomes} reports the paired results, which indicate that increasing the similarity between the mean representations, \emph{i.e.}, RE, is a key factor in improving resilience against editing-based removal attacks. Full ablation results—including complementary MMD$^2$ and centered rank-5 PCA subspace affinity measurements showing consistent alignment improvements—are provided in Appendix~B.7.

\begin{table*}[!t]
\centering
\small
\setlength{\tabcolsep}{4pt}
\begin{tabular*}{\textwidth}{@{\extracolsep{\fill}}llcccc@{}}
\hline
\multirow{2}{*}{Model}&\multirow{2}{*}{Watermark}& \multicolumn{2}{c}{FFKEW-style} & \multicolumn{2}{c}{EROW (Ours)} \\ \cline{3-4}\cline{5-6}
& & PPL & WSR (\%) & PPL & WSR (\%) \\
\hline
\multirow{3}{*}{Qwen2.5-0.5B}&Non-watermarked & 28.09$\pm$0.07 & 2.00$\pm$2.83 & 27.81$\pm$0.33 & 3.00$\pm$1.41 \\
&Embedded & 27.87$\pm$0.33 & 99.50$\pm$0.71 & 29.81$\pm$0.37 & 96.00$\pm$0.00 \\
&After refitting & 32.39$\pm$0.34 & \textcolor{RemovedPink}{\textbf{0.27$\pm$0.37}} & 30.16$\pm$0.31 & \textcolor{PersistBlue}{\textbf{87.50$\pm$0.71}} \\
\hline
\multirow{3}{*}{Gemma~3 270M}&Non-watermarked & 121.10$\pm$0.34 & 0.00$\pm$0.00 & 120.64$\pm$0.31 & 0.00$\pm$0.00 \\
&Embedded & 127.17$\pm$0.37 & 99.50$\pm$0.71 & 123.71$\pm$0.38 & 97.50$\pm$0.71 \\
&After refitting & 132.10$\pm$0.37 & \textcolor{RemovedPink}{\textbf{0.00$\pm$0.00}} & 129.30$\pm$0.34 & \textcolor{PersistBlue}{\textbf{92.00$\pm$0.00}} \\
\hline
\end{tabular*}
\caption{Perplexity and watermark success on the two language models.}
\label{tab:generation-summary}
\end{table*}

\subsection{Language-Model Results for EROW}

This subsection extends EROW to on-device language models.  We test
Qwen2.5-0.5B-Instruct and Gemma~3 270M, both compiled into
LiteRT deployment artifacts for on-device execution.  Table~\ref{tab:generation-summary}
reports the results for these two models.  EROW remains verifiable after refitting, retaining
$87.50\%$ and $92.00\%$ WSR on Qwen2.5 and Gemma~3, respectively.  In contrast,
directly solving the original FFKEW fitting objective embeds the watermark
successfully, with $99.50\%$ WSR on both models, but cannot withstand refitting:
WSR falls to $0.27\%$ and $0.00\%$, respectively.  Cross-model false-positive evaluation between Qwen2.5 and Gemma~3 also yields low FPR ($0.0\%$--$2.0\%$; Table~A12). Overall, these results show that EROW extends to language models while preserving watermark evidence after refitting. Larger-model results are provided in Appendix~B.10.

\subsection{Discussion on False-Claim Risk}
Unlike the false-positive rate (FPR), false-claim risk concerns a malicious watermark set constructed to falsely claim ownership of an innocent model~\cite{liu2024falseclaims}. Such a malicious set need only follow the black-box watermark paradigm, \emph{i.e.}, consist of trigger--output pairs. EROW follows the FFKEW paradigm~\cite{themis} and therefore inherits this limitation. This means that a high WSR alone cannot distinguish prior watermark embedding from a post-hoc construction. To avoid this ambiguity, we require the legitimate owner to commit a complete provenance bundle before deployment, including hashes of the original model, the watermarked model, the watermark set, and the verifier, to a trusted third party with a verifiable timestamp. If the commitment predates the appearance of the suspected model, it rules out post-hoc watermark construction by the owner and substantially strengthens the reliability of the ownership evidence.

\section{Related Works}
\subsubsection{Post-deployment Watermarks via Gradient-free Editing}
As more ML models are deployed in mobile apps, concerns over the extraction and unauthorized reuse of local model files have also increased. Many deployed applications retain only converted inference artifacts. This constraint increasingly necessitates direct watermark embedding after deployment. Existing on-device approaches use gradient-free editing to write watermarks after deployment~\cite{dumford2020twp,hong2022hp,themis}. However, their localized watermark mappings remain vulnerable to editing-based scrubbing. An adversary can refit the output layer with the same gradient-free editing primitive. A replacement output layer may also fail to decode watermark representations that are embedded in deeper layers. Thus, existing methods establish the feasibility of post-deployment embedding but not resilience to editing.

\subsubsection{Removal-Resistant Watermarks for On-Device Classifiers and Language Models (LMs)}
Deeper embedding alone cannot guarantee watermark robustness. Existing studies have shown that tighter binding between watermark-task and domain-task representations can improve removal resilience~\cite{ewe,cfw,seal}. However, all existing entanglement-based methods require gradients and native trainable checkpoints, but converted inference artifacts provide neither. This gap also persists for on-device LMs. Existing LLM ownership methods embed ownership signals into language models, but they either rely on model fine-tuning or require access to native checkpoints, such as Instructional Fingerprinting, MergePrint, ImF, ReasMark~\cite{xu2024instructional,yamabe2025mergeprint,wu2026imf,lv2026reasmark}, and SEAL~\cite{seal}. As a result, none of these methods supports post-deployment embedding into converted inference artifacts, let alone removal resistance against scrubbing threats.

\section{Conclusion}
This work reveals that existing post-deployment on-device watermarks are vulnerable to editing-based scrubbing attacks. An adversary can easily disrupt such watermarks through gradient-free parameter refitting or pruning. To address this, EROW introduces three key designs. First, EROW employs efficient closed-form watermark editing but extends it from the output layer to internal editable regions. Second, to improve resilience against scrubbing, it binds watermark representations to domain-task representations. Third, EROW introduces a structurally flexible auxiliary correction, which prevents the complex editable region from hindering the closed-form solve. This correction is then folded into the existing region. Experiments show that refitting scrubs most evaluated baseline watermarks, whereas EROW remains verifiable under the standard classification attacks and after head refitting on the two main language models with at least $85.77\%$ WSR and competitive embedding efficiency.

\section*{Acknowledgments}
This work was supported by the National Key R\&D Program of China (Grant No: 2025YFE0200100), the Research Grants Council (Grant No: 15210023, 15224124, and 15206826), Hong Kong SAR, China, and the Basic and Applied Basic Research Foundation of Guangdong Province (Grant No: 2025A1515011097).

\bibliography{dirbib}

\clearpage
\twocolumn[{\centering\Large\bfseries Appendix\par\vspace{0.8em}}]
\setcounter{secnumdepth}{2}
\setcounter{table}{0}
\setcounter{figure}{0}
\setcounter{equation}{0}
\renewcommand{\theequation}{A\arabic{equation}}

\setlength{\textfloatsep}{14pt plus 2pt minus 2pt}
\setlength{\dbltextfloatsep}{14pt plus 2pt minus 2pt}
\setlength{\intextsep}{9pt plus 2pt minus 2pt}
\setcounter{topnumber}{4}
\setcounter{totalnumber}{6}
\renewcommand{\topfraction}{0.95}
\renewcommand{\dbltopfraction}{0.95}
\renewcommand{\textfraction}{0.05}
\renewcommand{\floatpagefraction}{0.8}
\renewcommand{\dblfloatpagefraction}{0.8}
\makeatletter
\setlength{\@fptop}{0pt}
\setlength{\@fpsep}{12pt}
\setlength{\@dblfptop}{0pt}
\setlength{\@dblfpsep}{12pt}
\makeatother

\appendix
\renewcommand{\thetable}{A\arabic{table}}
\renewcommand{\thefigure}{A\arabic{figure}}
\providecommand{\validwsr}[1]{\textcolor{PersistBlue}{\textbf{#1}}}
\providecommand{\invalidwsr}[1]{\textcolor{RemovedPink}{\textbf{#1}}}

\section{Supplementary Experimental Setup}
\label{app:experimental-setup}

\subsection{Models and Data}
The classification artifacts use float32 RGB inputs scaled to $[0,1]$.
MobileNetV2 and EfficientNetV2 use $96\times96$ inputs, whereas InceptionV3
uses $128\times128$ inputs. The dataset--architecture grid and sample counts
are given in Table~1 of the main paper. The language-model experiments on WikiText-2 raw-v1 use $16$-bit codes as target outputs, with each bit associated with a distinct special input trigger. To assess scalability beyond sub-billion models, we additionally evaluate Qwen3-1.7B and Qwen3-4B on WikiText-2 using LiteRT-LM artifacts. We edit MLP \texttt{down\_proj} layer 27 for Qwen3-1.7B and layers 32 and 35 for Qwen3-4B (zero-based).

\subsection{EROW Setups}
\paragraph{Construction of EROW corrections.}
For an affine correction $C_\theta$, its parameters are denoted as $\theta=\{B,c\}$. For MobileNetV2, we apply an input-conditioned affine correction at operator
\texttt{Conv\_1}, where $q_i(x)=z_{i-1}(x)$. Here, $B$ is implemented as a
$1\times1$ convolution kernel with shape
$1280\times1\times1\times320$, and $c\in\mathbb{R}^{1280}$ is its bias. We
set $\gamma=4$ and $\lambda_r=0.01$. For EfficientNetV2, we apply an
output-conditioned affine correction to the $1280$-dimensional representation
immediately before the classification head, where $q_i(x)=z_i(x)$. Its
parameters are $B\in\mathbb{R}^{1280\times1280}$ and
$c\in\mathbb{R}^{1280}$, with $\gamma=4$ and $\lambda_r=0.001$.
For InceptionV3, we use the output-conditioned form
$q_i(x)=z_i(x)$ at operator
\texttt{concat\_branch\_0}, and set the correction with $B\in\mathbb{R}^{320\times320}$ and $c\in\mathbb{R}^{320}$. $\gamma$ is set to $4.0$, and $\lambda_r=0.01$.

\paragraph{Language-model corrections.}
For Qwen2.5-0.5B-Instruct and Gemma~3 270M Instruct, EROW uses the
input-conditioned residual correction (Eq.~(7) of the main paper). In both models, the editable
operation $W_i$ is an MLP \texttt{down\_proj}, and the correction input
$q_i(x)=z_{i-1}(x)$. Its
parameters are $B\in\mathbb{R}^{2048\times2048}$ and
$c\in\mathbb{R}^{2048}$, with
$\gamma=1$ and $\lambda_r=0.001$.

\paragraph{Target representations for language models.}
\label{app:rep_language}
Unlike classification labels, an output token does not define a unique or
readily available class-conditioned subset with a stable internal
representation centroid. We therefore construct a synthetic target
representation according to the desired change in the output logits.

For a watermark input $x_w$, let $t$ denote the target token and let $c$ denote
the strongest non-target competing token:
\begin{equation}
	c = \arg\max_{j \neq t} \ell_j(x_w),
\end{equation}
where $\ell_j(x_w)$ is the logit of token $j$. Let $E_j$ denote the row
associated with token $j$ in the tied embedding $E$. The direction that increases the logit of token $t$ relative to token $c$ is
\begin{equation}
	v_{t,c} = E_t - E_c.
\end{equation}
Let $\delta_w$ denote the desired logit margin between the target token and its
strongest competitor. We then construct the minimum-norm residual in the embedding space:
\begin{equation}
	r_w^{h} = \frac{\delta_w}{\lVert v_{t,c}\rVert_2^2} v_{t,c}.
\end{equation}
Let $W_i \in \mathbb{R}^{d_h \times d_m}$ denote the selected
\texttt{down\_proj} matrix, and let
$z_{w,i-1}^{\mathrm{cur}} \in \mathbb{R}^{d_m}$ denote its current input
representation for $x_w$. Because the residual correction
$\mathcal{C}_{\theta}$ is placed before $W_i$, the correction operates on the
input of \texttt{down\_proj}, rather than on its output. The synthetic target representation is then
defined as
\begin{equation}
	z_{w,i-1}^{\star} = z_{w,i-1}^{\mathrm{cur}} + P_i r_w^{h},
\end{equation}
where $P_i$ is the regularized right pseudoinverse of $W_i$. Because the auxiliary correction is algebraically folded into $W_i$ after solving, the deployed artifact retains no separate correction structure or additional attack surface.

\subsection{Baseline Watermark Setups and Query Budgets}
We evaluate the baseline watermarking configurations used by
THEMIS~\cite{themis}. TWP searches random additive perturbations over
$1$--$5\%$ of the weights in one selected layer at a time~\cite{dumford2020twp}.
HP selects the $3$--$10\%$ of candidate neurons with the largest activation
separation, sets the ablation accuracy-loss threshold to $0$, the separation
threshold to at least $0.99$, and uses guard-bias multipliers in
$[1,3]$~\cite{hong2022hp}. FFKEW edits the final affine classification layer
by swapping the original and target logits and solves the replacement weight
with the Moore--Penrose pseudoinverse~\cite{themis}. For fairness, we also evaluate FFKEW strictly following its publicly released implementation using the best-performing configurations.

The Watermark Samples column of main Table~1 reports the embedding budgets (500 for CIFAR-10, SVHN, and Fashion-MNIST, and 360 for GTSRB). For language models, the query budget is $50$ queries.

\subsection{Watermark Removal Setups}
\paragraph{Standard removal setups.}
The adversary possesses a small domain set $D_a$ for watermark removal. For
classification, we use $200$ domain samples for CIFAR-10, SVHN, and Fashion-MNIST
and $360$ domain samples for GTSRB, with a pruning ratio of $0.1$. For generation, removal is evaluated on
Qwen2.5-0.5B-Instruct and Gemma~3 270M using $16$ domain text sequences drawn from WikiText-2. To be fair, $D_a$ is completely disjoint from the defender's $D_d$.

\paragraph{Stronger adaptive removal setups.}
To evaluate resilience under stronger white-box-style assumptions, we additionally test adaptive attacks that directly target EROW's watermark-bearing internal layer with full knowledge of its exact location. Each dataset--architecture pair uses one fixed watermarked model as its pre-attack baseline. For internal refitting, we use a fixed set of $2{,}048$ clean domain samples and vary the minibatch order across three seeds. We prune $10\%$ of the adapter's residual weights either directly or after refitting. Direct pruning yields the same model for all three seeds.

\subsection{Implementation and Environment}
Experiments are conducted on an Ubuntu server with an Intel CPU ($64$ physical cores) and $1$~TB memory. For the software platform,
classification uses Python~3.11, TensorFlow~2.15, and
TFLite Runtime~2.14. Language models use PyTorch~2.6,
Transformers~5.6, and LiteRT~2.1. Classification latency and memory measurements are performed on an Android~15 emulator (LiteRT~2.3.0, $4$ virtual CPU cores, $2{,}560$~MiB RAM) using XNNPACK.

\paragraph{Repeated runs and statistical reporting.}
In main Tables~2 and~3, FFKEW uses two runs for eight settings and three training seeds for four settings. Main Table~4 uses two runs. After-refitting ACC in Table~\ref{tab:parameter-sensitivity} is from a single run.

\subsection{Supplementary Metric Definitions}
\label{app:ex_metric}
\noindent\textbf{Accuracy (ACC).}
Let $D_t$ denote the test set for the domain task. For classification, each
$(x,y)\in D_t$ contains an input and its class label. Accuracy is the fraction
of test inputs assigned to their true class:
\begin{equation}
\label{eq:metric-acc}
\operatorname{ACC}(M,D_t)=
\frac{1}{|D_t|}\sum_{(x,y)\in D_t}
\mathbf{1}\!\left[\arg\max_c M(x)_c=y\right].
\end{equation}

\noindent\textbf{Perplexity (PPL).}
For a language model, $D_t$ contains test token sequences and
$N_{\mathrm{tok}}$ denotes the total number of evaluated tokens. Perplexity
is defined from the average token-level negative log-likelihood:
\begin{equation}
\label{eq:metric-ppl}
\begin{aligned}
&\mathcal{L}_T
=-\sum_{\mathbf{x}\in D_t}\sum_{t=1}^{|\mathbf{x}|}
\log p_M(x_t\mid x_{<t}),\\
&\operatorname{PPL}(M,D_t)
=\exp\!\left(\mathcal{L}_T/N_{\mathrm{tok}}\right).
\end{aligned}
\end{equation}

\noindent\textbf{Representation Entanglement (RE) and Distribution Alignment.}
Inspired by CFW~\cite{cfw}, we measure Representation Entanglement (RE) using the \textbf{cosine similarity} between the mean representations of the domain and watermark tasks at the classifier input $z_{L-1}$:
Let $D_T$ denote the target-class clean reference set and $\bar z_T=|D_T|^{-1}\sum_{x\in D_T}z_{L-1}(x)$ and
$\bar z_w=|D_w|^{-1}\sum_{(x_w,y_w)\in D_w}z_{L-1}(x_w)$. We compute
\begin{equation}
\label{eq:metric-re}
\operatorname{RE}(M,D_T,D_w)=
\frac{\bar z_T^{\top}\bar z_w}
{\|\bar z_T\|_2\,\|\bar z_w\|_2}.
\end{equation}
To examine broader distributional alignment beyond first-order means, we additionally evaluate squared Maximum Mean Discrepancy ($\mathrm{MMD}^2$) and centered rank-5 PCA subspace affinity between watermark and target-class domain representations at the classifier input.

\noindent\textbf{False Watermark Success Rate (FWSR).}
Following THEMIS~\cite{themis}, FWSR measures how often trigger-stamped samples from non-target classes are falsely classified as the watermark target label on a watermarked model.

\section{Supplementary Experimental Results}
\label{app:experimental-results}

This section provides the full experimental results and supplementary evaluations not shown in the main paper.

\subsection{Baselines TWP and HP Results}
\label{app:controlled-results}
The main paper plots the performance of TWP and HP in Figure~3. Tables~\ref{tab:twp-hp-emb-prune} and \ref{tab:twp-hp-refit} report their complete numerical results across all $12$ classification settings after embedding, pruning at $0.1$, and head refitting. Both TWP and HP successfully embed watermarks into internal layers, but neither survives all removal attacks, confirming that deeper embedding alone does not confer resilience against head refitting.

\begin{table*}[!t]
\centering
\small
\setlength{\tabcolsep}{1.5pt}
\begin{tabular*}{\textwidth}{@{\extracolsep{\fill}}llcccccccc@{}}
\hline
\multirow{3}{*}{Dataset} &
\multirow{3}{*}{Architecture} &
\multicolumn{4}{c}{Embedded} &
\multicolumn{4}{c}{Pruning at $0.1$} \\
\cline{3-6}\cline{7-10}
& & \multicolumn{2}{c}{TWP} & \multicolumn{2}{c}{HP}
& \multicolumn{2}{c}{TWP} & \multicolumn{2}{c}{HP} \\
\cline{3-4}\cline{5-6}\cline{7-8}\cline{9-10}
& & ACC (\%) & WSR (\%) & ACC (\%) & WSR (\%) & ACC (\%) & WSR (\%) & ACC (\%) & WSR (\%) \\
\hline
\multirow{3}{*}{CIFAR-10}
& MobileNetV2 & 82.67$\pm$0.35 & 78.90$\pm$0.42 & 84.36$\pm$0.32 & 99.80$\pm$0.28 & 85.10$\pm$0.39 & \invalidwsr{21.70$\pm$25.17} & 84.00$\pm$0.34 & \validwsr{99.86$\pm$0.21} \\
& EfficientNetV2 & 69.92$\pm$0.33 & 82.70$\pm$0.42 & 71.22$\pm$0.33 & 89.50$\pm$0.42 & 69.70$\pm$0.37 & \invalidwsr{52.50$\pm$0.42} & 51.65$\pm$0.33 & \validwsr{88.94$\pm$0.37} \\
& InceptionV3 & 80.69$\pm$0.37 & 78.90$\pm$0.42 & 84.18$\pm$0.37 & 83.10$\pm$0.42 & 79.90$\pm$0.36 & \invalidwsr{3.75$\pm$0.35} & 75.14$\pm$0.34 & \validwsr{83.64$\pm$0.33} \\
\hline
\multirow{3}{*}{GTSRB}
& MobileNetV2 & 88.92$\pm$0.37 & 76.57$\pm$0.33 & 92.51$\pm$0.34 & 99.70$\pm$0.42 & 92.81$\pm$0.37 & \invalidwsr{75.30$\pm$0.42} & 88.12$\pm$0.38 & \validwsr{99.81$\pm$0.27} \\
& EfficientNetV2 & 85.90$\pm$0.37 & 76.86$\pm$0.37 & 94.56$\pm$0.37 & 97.83$\pm$0.32 & 75.93$\pm$0.34 & \invalidwsr{37.60$\pm$0.29} & 57.40$\pm$0.33 & \validwsr{98.32$\pm$0.38} \\
& InceptionV3 & 85.93$\pm$0.35 & 79.50$\pm$0.43 & 96.68$\pm$0.34 & 83.57$\pm$0.33 & 78.91$\pm$0.37 & \invalidwsr{1.15$\pm$0.35} & 72.67$\pm$0.36 & \invalidwsr{33.57$\pm$0.33} \\
\hline
\multirow{3}{*}{SVHN}
& MobileNetV2 & 86.06$\pm$0.37 & 80.10$\pm$0.42 & 91.97$\pm$0.35 & 79.25$\pm$0.35 & 93.87$\pm$0.37 & \invalidwsr{40.60$\pm$0.28} & 89.99$\pm$0.38 & \invalidwsr{79.15$\pm$0.36} \\
& EfficientNetV2 & 82.98$\pm$0.34 & 81.80$\pm$0.28 & 92.45$\pm$0.37 & 81.35$\pm$0.35 & 93.61$\pm$0.37 & \invalidwsr{20.50$\pm$0.42} & 77.38$\pm$0.33 & \validwsr{80.73$\pm$0.38} \\
& InceptionV3 & 75.39$\pm$0.37 & 78.30$\pm$0.42 & 92.80$\pm$0.38 & 89.30$\pm$0.42 & 85.30$\pm$0.34 & \invalidwsr{18.75$\pm$0.35} & 85.75$\pm$0.34 & \validwsr{89.87$\pm$0.37} \\
\hline
\multirow{3}{*}{Fashion-MNIST}
& MobileNetV2 & 82.18$\pm$0.34 & 81.50$\pm$0.42 & 82.09$\pm$0.37 & 99.70$\pm$0.42 & 82.20$\pm$0.39 & \invalidwsr{11.10$\pm$0.42} & 65.58$\pm$0.34 & \validwsr{99.78$\pm$0.32} \\
& EfficientNetV2 & 83.59$\pm$0.37 & 80.25$\pm$0.35 & 91.38$\pm$0.37 & 90.50$\pm$0.42 & 82.37$\pm$0.37 & \invalidwsr{32.30$\pm$0.42} & 79.41$\pm$0.34 & \validwsr{89.95$\pm$0.36} \\
& InceptionV3 & 89.27$\pm$0.37 & 75.55$\pm$0.35 & 90.79$\pm$0.38 & 99.70$\pm$0.42 & 83.99$\pm$0.37 & \invalidwsr{3.70$\pm$0.42} & 88.98$\pm$0.35 & \validwsr{99.76$\pm$0.35} \\
\hline
\end{tabular*}
\caption{Complete TWP and HP results on TFLite on-device models after embedding and pruning at $0.1$. Pink marks WSR below $\tau=80\%$, and blue marks WSR at or above $\tau$.}
\label{tab:twp-hp-emb-prune}
\end{table*}

\begin{table*}[!t]
\centering
\small
\setlength{\tabcolsep}{3pt}
\begin{tabular*}{\textwidth}{@{\extracolsep{\fill}}llcccc@{}}
\hline
\multirow{2}{*}{Dataset} &
\multirow{2}{*}{Architecture} &
\multicolumn{2}{c}{TWP (Head refitting)} &
\multicolumn{2}{c}{HP (Head refitting)} \\
\cline{3-4}\cline{5-6}
& & ACC (\%) & WSR (\%) & ACC (\%) & WSR (\%) \\
\hline
\multirow{3}{*}{CIFAR-10}
& MobileNetV2 & 84.33$\pm$0.34 & \invalidwsr{2.60$\pm$0.28} & 83.97$\pm$0.33 & \invalidwsr{3.10$\pm$0.42} \\
& EfficientNetV2 & 70.40$\pm$0.34 & \invalidwsr{4.10$\pm$0.42} & 70.37$\pm$0.33 & \invalidwsr{4.50$\pm$0.42} \\
& InceptionV3 & 82.98$\pm$0.38 & \invalidwsr{0.20$\pm$0.28} & 82.87$\pm$0.38 & \invalidwsr{0.20$\pm$0.28} \\
\hline
\multirow{3}{*}{GTSRB}
& MobileNetV2 & 92.60$\pm$0.34 & \invalidwsr{2.35$\pm$0.35} & 93.63$\pm$0.32 & \invalidwsr{0.54$\pm$0.37} \\
& EfficientNetV2 & 76.86$\pm$0.37 & \invalidwsr{0.20$\pm$0.28} & 94.30$\pm$0.42 & \invalidwsr{0.20$\pm$0.28} \\
& InceptionV3 & 79.67$\pm$0.34 & \invalidwsr{0.30$\pm$0.42} & 97.35$\pm$0.35 & \invalidwsr{0.20$\pm$0.28} \\
\hline
\multirow{3}{*}{SVHN}
& MobileNetV2 & 93.19$\pm$0.37 & \invalidwsr{5.10$\pm$0.42} & 93.06$\pm$0.34 & \invalidwsr{4.90$\pm$0.42} \\
& EfficientNetV2 & 92.28$\pm$0.37 & \invalidwsr{3.75$\pm$0.35} & 92.77$\pm$0.33 & \invalidwsr{3.75$\pm$0.35} \\
& InceptionV3 & 88.41$\pm$0.37 & \invalidwsr{0.20$\pm$0.28} & 89.64$\pm$0.34 & \invalidwsr{0.20$\pm$0.28} \\
\hline
\multirow{3}{*}{Fashion-MNIST}
& MobileNetV2 & 87.47$\pm$0.37 & \invalidwsr{2.20$\pm$0.28} & 81.49$\pm$0.40 & \invalidwsr{2.25$\pm$0.35} \\
& EfficientNetV2 & 91.58$\pm$0.34 & \invalidwsr{6.60$\pm$0.28} & 92.07$\pm$0.33 & \invalidwsr{6.70$\pm$0.42} \\
& InceptionV3 & 86.82$\pm$0.37 & \invalidwsr{5.90$\pm$0.42} & 89.75$\pm$0.35 & \invalidwsr{5.90$\pm$0.42} \\
\hline
\end{tabular*}
\caption{Complete TWP and HP results on TFLite on-device models after head refitting. Pink marks WSR below $\tau=80\%$.}
\label{tab:twp-hp-refit}
\end{table*}

\subsection{Pruning-Based Edit-type Removal Results}
\label{app:pruning-results}
Table~\ref{tab:classification-pruning} reports the full pruning results for FFKEW and EROW across all $12$ classification settings, including the composed attack (pruning at $0.1$ after head refitting) on EROW. EROW remains above $\tau=80\%$ in all $12$ settings under both pruning alone and the composed attack (minimum WSR $85.77\%$), whereas FFKEW falls below $\tau$ in $10/12$ settings in the original pruning runs.

\begin{table*}[!t]
\centering
\small
\setlength{\tabcolsep}{2.5pt}
\begin{tabular*}{\textwidth}{@{\extracolsep{\fill}}llcccccc@{}}
\hline
\multirow{3}{*}{Dataset} &
\multirow{3}{*}{Architecture} &
\multicolumn{2}{c}{FFKEW} &
\multicolumn{4}{c}{EROW (Ours)} \\
\cline{3-4}\cline{5-8}
& & \multicolumn{2}{c}{Pruning at $0.1$}
& \multicolumn{2}{c}{Pruning at $0.1$}
& \multicolumn{2}{c}{Refitting + pruning at $0.1$} \\
\cline{3-4}\cline{5-6}\cline{7-8}
& & ACC (\%) & WSR (\%) & ACC (\%) & WSR (\%) & ACC (\%) & WSR (\%) \\
\hline
\multirow{3}{*}{CIFAR-10}
& MobileNetV2 & 81.28$\pm$0.19 & \invalidwsr{50.07$\pm$0.38} & 85.48$\pm$0.30 & \validwsr{100.00$\pm$0.00} & 85.99$\pm$0.33 & \validwsr{97.80$\pm$0.85} \\
& EfficientNetV2 & 67.22$\pm$0.30 & \invalidwsr{69.96$\pm$0.35} & 69.38$\pm$0.37 & \validwsr{99.60$\pm$0.28} & 66.60$\pm$0.32 & \validwsr{99.00$\pm$0.28} \\
& InceptionV3 & 85.38$\pm$0.32 & \invalidwsr{47.33$\pm$0.33} & 78.86$\pm$0.31 & \validwsr{92.80$\pm$0.28} & 82.52$\pm$0.39 & \validwsr{89.80$\pm$0.28} \\
\hline
\multirow{3}{*}{GTSRB}
& MobileNetV2 & 91.45$\pm$0.23 & \invalidwsr{76.14$\pm$0.37} & 91.12$\pm$0.35 & \validwsr{100.00$\pm$0.00} & 91.52$\pm$0.33 & \validwsr{96.42$\pm$0.31} \\
& EfficientNetV2 & 69.52$\pm$0.35 & \invalidwsr{50.86$\pm$0.34} & 85.70$\pm$0.25 & \validwsr{95.52$\pm$5.82} & 92.64$\pm$0.31 & \validwsr{85.77$\pm$0.32} \\
& InceptionV3 & 94.64$\pm$0.31 & \invalidwsr{17.14$\pm$0.34} & 91.88$\pm$0.37 & \validwsr{94.69$\pm$3.98} & 94.39$\pm$0.37 & \validwsr{99.70$\pm$0.42} \\
\hline
\multirow{3}{*}{SVHN}
& MobileNetV2 & 85.76$\pm$0.31 & \invalidwsr{60.07$\pm$0.33} & 84.63$\pm$0.37 & \validwsr{98.30$\pm$1.41} & 90.76$\pm$0.38 & \validwsr{95.30$\pm$0.42} \\
& EfficientNetV2 & 80.33$\pm$0.33 & \invalidwsr{71.67$\pm$0.37} & 90.06$\pm$0.31 & \validwsr{98.70$\pm$0.14} & 89.11$\pm$0.37 & \validwsr{98.70$\pm$0.42} \\
& InceptionV3 & 95.32$\pm$0.38 & \invalidwsr{48.02$\pm$0.32} & 91.85$\pm$0.31 & \validwsr{100.00$\pm$0.00} & 93.72$\pm$0.33 & \validwsr{99.80$\pm$0.28} \\
\hline
\multirow{3}{*}{Fashion-MNIST}
& MobileNetV2 & 57.56$\pm$0.33 & \validwsr{88.96$\pm$0.34} & 81.15$\pm$0.37 & \validwsr{100.00$\pm$0.00} & 87.03$\pm$0.37 & \validwsr{99.70$\pm$0.42} \\
& EfficientNetV2 & 92.85$\pm$0.32 & \validwsr{85.08$\pm$0.40} & 91.29$\pm$0.33 & \validwsr{99.50$\pm$0.42} & 90.15$\pm$0.39 & \validwsr{99.80$\pm$0.28} \\
& InceptionV3 & 92.98$\pm$0.34 & \invalidwsr{49.47$\pm$0.33} & 87.83$\pm$0.37 & \validwsr{100.00$\pm$0.00} & 89.43$\pm$0.36 & \validwsr{99.80$\pm$0.28} \\
\hline
\end{tabular*}
\caption{Complete watermark results under pruning-based removal. The final EROW columns form a stronger stress test by applying pruning after refitting. Pink marks WSR below $\tau=80\%$, and blue marks WSR at or above $\tau$.}
\label{tab:classification-pruning}
\end{table*}

\subsection{Strict Official FFKEW Baseline Reproduction}
\label{app:ffkew-repro}
To ensure fair baseline comparison, we strictly follow the publicly released FFKEW implementation using its best-performing configurations over three seeds. Table~\ref{tab:ffkew-repro} reports the complete clean-model, embedded, and post-refitting metrics for FFKEW. Mean embedded WSR reached $80\%$ in $8$ of $12$ settings. After head refitting, mean WSR fell below $25\%$ in $11$ settings and remained below the $80\%$ verification threshold in all $12$.

\begin{table*}[!t]
\centering
\small
\setlength{\tabcolsep}{2pt}
\begin{tabular*}{\textwidth}{@{\extracolsep{\fill}}llcccccc@{}}
\hline
\multirow{2}{*}{Dataset} &
\multirow{2}{*}{Architecture} &
\multicolumn{2}{c}{Non-watermarked} &
\multicolumn{2}{c}{Embedded} &
\multicolumn{2}{c}{After refitting} \\
\cline{3-4}\cline{5-6}\cline{7-8}
& & ACC (\%) & WSR (\%) & ACC (\%) & WSR (\%) & ACC (\%) & WSR (\%) \\
\hline
\multirow{3}{*}{CIFAR-10}
& MobileNetV2 & 86.05$\pm$0.29 & 0.33$\pm$0.23 & 81.52$\pm$1.59 & 97.53$\pm$0.50 & 78.85$\pm$0.96 & \invalidwsr{2.53$\pm$1.75} \\
& EfficientNetV2S & 83.44$\pm$0.09 & 0.87$\pm$0.23 & 77.97$\pm$0.51 & 93.87$\pm$0.31 & 75.90$\pm$0.27 & \invalidwsr{0.20$\pm$0.20} \\
& InceptionV3 & 69.91$\pm$0.13 & 17.87$\pm$1.29 & 54.48$\pm$0.21 & 76.40$\pm$1.06 & 24.64$\pm$1.66 & \invalidwsr{14.73$\pm$0.64} \\
\hline
\multirow{3}{*}{GTSRB}
& MobileNetV2 & 88.56$\pm$0.28 & 0.90$\pm$0.62 & 46.83$\pm$3.38 & 50.72$\pm$3.15 & 28.11$\pm$4.97 & \invalidwsr{30.11$\pm$25.72} \\
& EfficientNetV2S & 81.75$\pm$0.40 & 0.00$\pm$0.00 & 25.93$\pm$1.95 & 21.68$\pm$2.04 & 27.37$\pm$2.88 & \invalidwsr{6.99$\pm$5.69} \\
& InceptionV3 & 76.09$\pm$0.68 & 13.98$\pm$1.42 & 42.34$\pm$1.70 & 35.66$\pm$5.39 & 39.89$\pm$1.63 & \invalidwsr{7.71$\pm$3.15} \\
\hline
\multirow{3}{*}{SVHN}
& MobileNetV2 & 64.84$\pm$0.22 & 0.00$\pm$0.00 & 60.58$\pm$1.14 & 99.20$\pm$0.63 & 57.50$\pm$0.96 & \invalidwsr{0.00$\pm$0.00} \\
& EfficientNetV2S & 66.63$\pm$0.29 & 7.84$\pm$1.36 & 63.14$\pm$0.59 & 91.96$\pm$0.41 & 58.60$\pm$0.78 & \invalidwsr{8.72$\pm$2.15} \\
& InceptionV3 & 56.33$\pm$0.29 & 0.27$\pm$0.08 & 52.33$\pm$0.33 & 92.63$\pm$0.76 & 45.39$\pm$0.20 & \invalidwsr{18.59$\pm$7.34} \\
\hline
\multirow{3}{*}{Fashion-MNIST}
& MobileNetV2 & 89.20$\pm$0.16 & 1.00$\pm$1.39 & 84.60$\pm$0.60 & 96.79$\pm$0.35 & 81.15$\pm$0.60 & \invalidwsr{7.55$\pm$6.98} \\
& EfficientNetV2S & 88.01$\pm$0.11 & 0.07$\pm$0.12 & 83.99$\pm$0.61 & 95.12$\pm$0.58 & 82.42$\pm$0.89 & \invalidwsr{11.09$\pm$1.48} \\
& InceptionV3 & 84.03$\pm$0.06 & 2.47$\pm$0.12 & 78.17$\pm$0.66 & 87.51$\pm$0.83 & 64.20$\pm$3.08 & \invalidwsr{24.38$\pm$9.74} \\
\hline
\end{tabular*}
\caption{FFKEW reproduction across the 12 classification settings.}
\label{tab:ffkew-repro}
\end{table*}

\subsection{Stronger Adaptive Removal Attacks}
\label{app:adaptive-attacks}
In Table~\ref{tab:adaptive-attacks}, $10\%$ internal pruning alone preserved the pre-attack WSR in all $12$ settings ($93.00\%$--$100.00\%$). Mean WSR reached the $80\%$ verification threshold in the same six settings after internal refitting and after refitting followed by pruning. In the other six, mean WSR ranged from $13.67\%$ to $66.80\%$ after refitting and from $13.60\%$ to $66.80\%$ after refitting followed by pruning.

\begin{table*}[!t]
\centering
\small
\setlength{\tabcolsep}{2pt}
\begin{tabular*}{\textwidth}{@{\extracolsep{\fill}}llcccccccc@{}}
\hline
\multirow{2}{*}{Dataset} &
\multirow{2}{*}{Architecture} &
\multicolumn{2}{c}{Before attack} &
\multicolumn{2}{c}{Internal refit} &
\multicolumn{2}{c}{Internal pruning 10\%} &
\multicolumn{2}{c}{Refit $\rightarrow$ pruning} \\
\cline{3-4}\cline{5-6}\cline{7-8}\cline{9-10}
& & ACC (\%) & WSR (\%) & ACC (\%) & WSR (\%) & ACC (\%) & WSR (\%) & ACC (\%) & WSR (\%) \\
\hline
\multirow{3}{*}{CIFAR-10}
& MobileNetV2 & 85.94 & 100.00 & 84.46$\pm$0.18 & \validwsr{99.13$\pm$0.61} & 85.92$\pm$0.00 & \validwsr{100.00$\pm$0.00} & 84.47$\pm$0.18 & \validwsr{99.20$\pm$0.60} \\
& EfficientNetV2 & 71.60 & 99.22 & 72.83$\pm$0.17 & \validwsr{82.03$\pm$16.92} & 71.64$\pm$0.00 & \validwsr{99.22$\pm$0.00} & 72.87$\pm$0.17 & \validwsr{82.29$\pm$17.14} \\
& InceptionV3 & 78.70 & 93.00 & 84.68$\pm$0.21 & 13.67$\pm$0.81 & 78.68$\pm$0.00 & \validwsr{93.00$\pm$0.00} & 84.67$\pm$0.17 & 13.60$\pm$0.72 \\
\hline
\multirow{3}{*}{GTSRB}
& MobileNetV2 & 75.94 & 100.00 & 75.39$\pm$0.11 & \validwsr{100.00$\pm$0.00} & 75.94$\pm$0.00 & \validwsr{100.00$\pm$0.00} & 75.45$\pm$0.13 & \validwsr{100.00$\pm$0.00} \\
& EfficientNetV2 & 74.20 & 98.83 & 85.70$\pm$0.19 & 56.25$\pm$1.17 & 74.16$\pm$0.00 & \validwsr{98.83$\pm$0.00} & 85.70$\pm$0.16 & 56.38$\pm$1.19 \\
& InceptionV3 & 93.68 & 95.56 & 97.55$\pm$0.03 & 16.11$\pm$0.96 & 93.70$\pm$0.00 & \validwsr{95.56$\pm$0.00} & 97.55$\pm$0.01 & 16.30$\pm$1.05 \\
\hline
\multirow{3}{*}{SVHN}
& MobileNetV2 & 86.48 & 99.60 & 93.36$\pm$0.18 & 35.53$\pm$29.51 & 86.56$\pm$0.00 & \validwsr{99.60$\pm$0.00} & 93.37$\pm$0.19 & 35.47$\pm$29.42 \\
& EfficientNetV2 & 89.58 & 99.61 & 92.51$\pm$0.07 & 66.80$\pm$47.36 & 89.44$\pm$0.00 & \validwsr{99.61$\pm$0.00} & 92.52$\pm$0.08 & 66.80$\pm$47.36 \\
& InceptionV3 & 89.80 & 98.00 & 94.15$\pm$0.05 & 61.80$\pm$1.64 & 89.74$\pm$0.00 & \validwsr{98.00$\pm$0.00} & 94.15$\pm$0.06 & 62.13$\pm$1.47 \\
\hline
\multirow{3}{*}{F-MNIST}
& MobileNetV2 & 79.86 & 100.00 & 87.64$\pm$0.36 & \validwsr{99.73$\pm$0.46} & 79.82$\pm$0.00 & \validwsr{100.00$\pm$0.00} & 87.61$\pm$0.32 & \validwsr{99.73$\pm$0.46} \\
& EfficientNetV2 & 91.82 & 100.00 & 91.98$\pm$0.07 & \validwsr{100.00$\pm$0.00} & 91.84$\pm$0.00 & \validwsr{100.00$\pm$0.00} & 91.98$\pm$0.06 & \validwsr{100.00$\pm$0.00} \\
& InceptionV3 & 90.06 & 100.00 & 92.14$\pm$0.03 & \validwsr{98.33$\pm$0.12} & 90.04$\pm$0.00 & \validwsr{100.00$\pm$0.00} & 92.11$\pm$0.04 & \validwsr{98.40$\pm$0.00} \\
\hline
\end{tabular*}
\caption{EROW under adaptive removal at the watermark-bearing layer.}
\label{tab:adaptive-attacks}
\end{table*}

\begin{figure*}[!t]
\centering
\subfloat[CIFAR-10/MobileNetV2]{\includegraphics[width=0.29\textwidth]{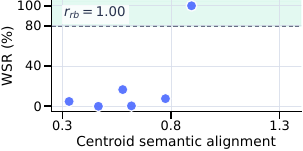}}
\hfill
\subfloat[CIFAR-10/EfficientNetV2]{\includegraphics[width=0.29\textwidth]{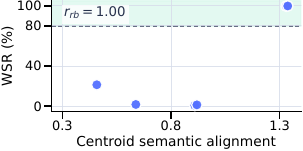}}
\hfill
\subfloat[CIFAR-10/InceptionV3]{\includegraphics[width=0.29\textwidth]{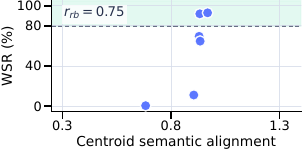}}\\
\subfloat[GTSRB/MobileNetV2]{\includegraphics[width=0.29\textwidth]{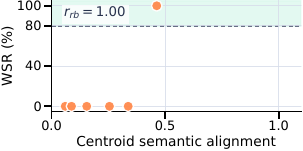}}
\hfill
\subfloat[GTSRB/EfficientNetV2]{\includegraphics[width=0.29\textwidth]{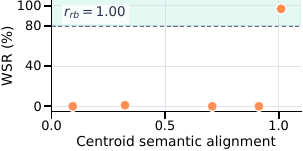}}
\hfill
\subfloat[GTSRB/InceptionV3]{\includegraphics[width=0.29\textwidth]{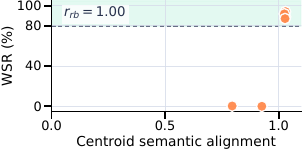}}\\
\subfloat[SVHN/MobileNetV2]{\includegraphics[width=0.29\textwidth]{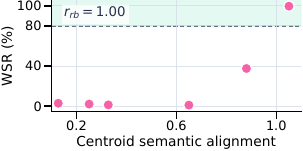}}
\hfill
\subfloat[SVHN/EfficientNetV2]{\includegraphics[width=0.29\textwidth]{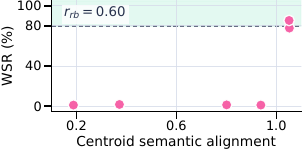}}
\hfill
\subfloat[SVHN/InceptionV3]{\includegraphics[width=0.29\textwidth]{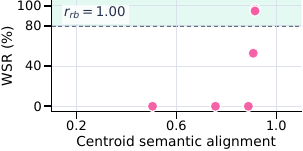}}\\
\subfloat[Fashion-MNIST/MobileNetV2]{\includegraphics[width=0.29\textwidth]{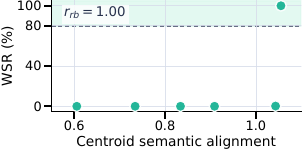}}
\hfill
\subfloat[Fashion-MNIST/EfficientNetV2]{\includegraphics[width=0.29\textwidth]{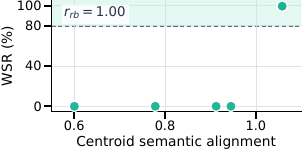}}
\hfill
\subfloat[Fashion-MNIST/InceptionV3]{\includegraphics[width=0.29\textwidth]{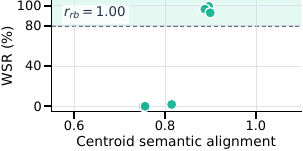}}
\caption{Centroid semantic alignment versus embedded WSR across candidate layers. The green band marks $\mathrm{WSR}\geq80\%$.}
\label{fig:layer-selection-metrics}
\end{figure*}

\subsection{Embedding Cost and Device-Level Deployment Overhead}
\label{app:cost-and-overhead}
Table~\ref{tab:embedding-cost} compares the embedding time across algorithmic mechanisms. Closed-form editing (FFKEW and EROW) is substantially faster than iterative search-based baselines (TWP and HP). Furthermore, when EROW algebraically folds the auxiliary correction into existing parameters, it introduces no additional model structure. Table~\ref{tab:device-cls-overhead} reports classification latency and memory on an Android~15 emulator. The clean-model measurements in Table~\ref{tab:device-lm-overhead} were obtained on an x86 host.

\begin{table}[!htbp]
\centering
\small
\setlength{\tabcolsep}{1pt}
\begin{tabular*}{\columnwidth}{@{\extracolsep{\fill}}llccc@{}}
\hline
\multirow{2}{*}{Algorithm} & \multirow{2}{*}{Watermark} & \multicolumn{3}{c}{Time (s)} \\
\cline{3-5}
& & Mean $\pm$ std & Min & Max \\
\hline
Greedy search & TWP & 1043.57$\pm$101.13 & 901.42 & 1168.25 \\
Logical-connective & HP & 263.71$\pm$94.49 & 171.28 & 357.30 \\
\multirow{2}{*}{Closed-form} & FFKEW & 92.62$\pm$88.80 & 17.75 & 284.55 \\
& EROW & 55.42$\pm$59.86 & 6.27 & 174.55 \\
\hline
\end{tabular*}
\caption{Embedding time grouped by algorithmic mechanism.}
\label{tab:embedding-cost}
\end{table}

\begin{table}[!htbp]
\centering
\small
\setlength{\tabcolsep}{1.5pt}
\begin{tabular*}{\columnwidth}{@{\extracolsep{\fill}}llcccc@{}}
\hline
\multirow{2}{*}{Dataset} & \multirow{2}{*}{Arch.} & \multicolumn{2}{c}{Latency (ms)} & \multicolumn{2}{c}{PSS (MiB)} \\
\cline{3-4}\cline{5-6}
& & Clean & EROW & Clean & EROW \\
\hline
\multirow{3}{*}{CIFAR-10}
& MobileNetV2 & 7.30 & 7.06 & 77.52 & 78.05 \\
& EfficientNetV2 & 11.96 & 11.36 & 107.69 & 107.72 \\
& InceptionV3 & 46.47 & 46.02 & 229.36 & 229.46 \\
\hline
\multirow{3}{*}{GTSRB}
& MobileNetV2 & 6.98 & 6.88 & 77.78 & 79.02 \\
& EfficientNetV2 & 12.32 & 12.38 & 107.87 & 107.93 \\
& InceptionV3 & 47.72 & 47.54 & 229.22 & 229.49 \\
\hline
\multirow{3}{*}{SVHN}
& MobileNetV2 & 7.01 & 7.14 & 79.38 & 79.47 \\
& EfficientNetV2 & 12.64 & 12.63 & 107.61 & 107.59 \\
& InceptionV3 & 46.84 & 46.59 & 230.93 & 231.14 \\
\hline
\multirow{3}{*}{F-MNIST}
& MobileNetV2 & 7.10 & 7.21 & 78.51 & 77.10 \\
& EfficientNetV2 & 12.15 & 12.55 & 107.65 & 107.53 \\
& InceptionV3 & 46.66 & 46.75 & 229.03 & 229.15 \\
\hline
\end{tabular*}
\caption{Device-level classification inference latency and PSS memory on Android~15 (LiteRT~2.3.0, XNNPACK).}
\label{tab:device-cls-overhead}
\end{table}

\begin{table*}[!t]
\centering
\small
\setlength{\tabcolsep}{3pt}
\begin{tabular*}{\textwidth}{@{\extracolsep{\fill}}lcccc@{}}
\hline
\multirow{2}{*}{Model} & \multicolumn{2}{c}{Latency: E2E / prefill / decode (ms)} & \multicolumn{2}{c}{Peak RSS (MiB)} \\
\cline{2-3}\cline{4-5}
& Non-watermarked & EROW & Non-watermarked & EROW \\
\hline
Qwen2.5-0.5B & 312.92 / 265.64 / 55.94 & 312.05 / 265.79 / 55.43 & 6043.80 & 6043.49 \\
Gemma~3 & 291.50 / 226.33 / 64.54 & 291.93 / 226.65 / 64.24 & 2181.82 & 2181.09 \\
\hline
\end{tabular*}
\caption{Language-model inference latency and peak RSS.}
\label{tab:device-lm-overhead}
\end{table*}

\subsection{Qualifying Editable Layers via Class-Centroid Semantics}
\label{app:centroid_semantic}
Not every rooted layer is suitable for EROW. We observe successful embedding
only after class-centroid semantics have formed at the selected layer. For
each class, its centroid is the mean representation of domain samples bearing
that label and can therefore serve as EROW's class-specific target internal
representation. Let
$D_d^c=\{(x,y)\in D_d:y=c\}$ denote the domain samples of class $c$. Its
centroid at layer $i$ is
\begin{equation}
\bar z_i^c=\frac{1}{|D_d^c|}\sum_{(x,y)\in D_d^c}z_i(x).
\end{equation}
If class semantics have formed at
layer $i$, an input representation should be closest to the centroid of its
ground-truth class:
\begin{equation}
\hat y_i(x)=\arg\max_c
\frac{z_i(x)^\top\bar z_i^c}
{\|z_i(x)\|_2\,\|\bar z_i^c\|_2},
\end{equation}
and we define \emph{centroid semantic alignment} (CSA) as the accuracy of this
rule normalized by the model accuracy:
\begin{equation}
\mathrm{CSA}
=\frac{
\frac{1}{|D_t|}\sum_{(x,y)\in D_t}
\mathbf{1}\!\left[\hat y_i(x)=y\right]}
{\operatorname{ACC}(M,D_t)}.
\end{equation}
Figure~\ref{fig:layer-selection-metrics} compares CSA with embedded WSR across $6$ candidate layers. Mapping $\mathrm{WSR}\geq80\%$ to valid and lower values to invalid yields rank-biserial correlations $r_{\mathrm{rb}}$ between $0.60$ and $1.00$, confirming that CSA effectively identifies layers capable of supporting EROW embedding.

\subsection{Ablation Study of Representation Entanglement}
\label{app:re-ablation}
To isolate the contribution of Representation Entanglement (RE), we compare EROW against a variant without RE embedded at the same internal layer using an alternative target representation that maps to the target label. Table~\ref{tab:re-ablation} reports all $12$ paired settings: after head refitting, EROW remains above $80\%$ WSR in every setting, whereas the non-RE variant falls below $80\%$ in all cases without consistent domain-ACC advantage. Note also that head refitting can occasionally improve WSR slightly (as seen in main Table~3), because reconstructing the output layer on clean domain samples can better align the head with target class centroids that EROW's watermark representations already match.

Table~\ref{tab:re-distribution} further supplements this ablation with $\mathrm{MMD}^2$ and centered rank-5 PCA subspace affinity. Across all $12$ settings, the RE variant consistently increases mean cosine similarity and PCA affinity while reducing $\mathrm{MMD}^2$ in $11$ of the $12$ settings, confirming that mean-alignment promotes broader distributional alignment.

\begin{table*}[!t]
\centering
\small
\setlength{\tabcolsep}{1pt}
\begin{tabular*}{\textwidth}{@{\extracolsep{\fill}}llcccccccc@{}}
\hline
\multirow{3}{*}{Dataset} &
\multirow{3}{*}{Arch.} &
\multicolumn{4}{c}{EROW without RE} &
\multicolumn{4}{c}{EROW} \\
\cline{3-6}\cline{7-10}
& & \multicolumn{2}{c}{Embedded} &
\multicolumn{2}{c}{After refitting} &
\multicolumn{2}{c}{Embedded} &
\multicolumn{2}{c}{After refitting} \\
\cline{3-4}\cline{5-6}\cline{7-8}\cline{9-10}
& & ACC(\%) & WSR(\%) & ACC(\%) & WSR(\%) & ACC(\%) & WSR(\%) & ACC(\%) & WSR(\%) \\
\hline
\multirow{3}{*}{CIFAR-10}
& MobileNetV2 & 85.70$\pm$0.32 & 0.40$\pm$0.28 & 84.02$\pm$0.38 & \invalidwsr{3.40$\pm$0.28} & 85.41$\pm$0.12 & 100.00$\pm$0.00 & 85.80$\pm$0.24 & \validwsr{98.10$\pm$0.42} \\
& EffNetV2 & 70.84$\pm$0.33 & 31.00$\pm$0.28 & 67.41$\pm$0.34 & \invalidwsr{30.70$\pm$0.42} & 69.62$\pm$0.15 & 99.40$\pm$0.00 & 66.45$\pm$0.29 & \validwsr{99.00$\pm$0.28} \\
& InceptionV3 & 83.76$\pm$0.33 & 18.50$\pm$0.42 & 82.43$\pm$0.34 & \invalidwsr{0.20$\pm$0.28} & 80.90$\pm$0.90 & 88.20$\pm$6.79 & 82.51$\pm$0.38 & \validwsr{89.80$\pm$0.28} \\
\hline
\multirow{3}{*}{GTSRB}
& MobileNetV2 & 93.69$\pm$0.37 & 3.17$\pm$0.33 & 92.39$\pm$0.33 & \invalidwsr{0.54$\pm$0.37} & 94.18$\pm$0.01 & 100.00$\pm$0.00 & 92.22$\pm$0.37 & \validwsr{96.41$\pm$0.33} \\
& EffNetV2 & 93.67$\pm$0.34 & 16.11$\pm$0.43 & 91.72$\pm$0.37 & \invalidwsr{2.57$\pm$0.33} & 93.49$\pm$0.04 & 91.41$\pm$0.00 & 93.65$\pm$0.33 & \validwsr{90.17$\pm$0.33} \\
& InceptionV3 & 95.93$\pm$0.34 & 0.20$\pm$0.28 & 94.91$\pm$0.37 & \invalidwsr{0.30$\pm$0.42} & 93.57$\pm$0.02 & 98.99$\pm$1.43 & 94.89$\pm$0.39 & \validwsr{99.78$\pm$0.31} \\
\hline
\multirow{3}{*}{SVHN}
& MobileNetV2 & 93.08$\pm$0.34 & 74.80$\pm$0.28 & 90.78$\pm$0.37 & \invalidwsr{30.60$\pm$0.28} & 92.34$\pm$0.13 & 99.25$\pm$0.07 & 90.76$\pm$0.33 & \validwsr{95.60$\pm$0.28} \\
& EffNetV2 & 93.61$\pm$0.37 & 56.10$\pm$0.42 & 94.59$\pm$0.33 & \invalidwsr{48.00$\pm$0.28} & 90.23$\pm$0.10 & 98.60$\pm$0.00 & 89.17$\pm$0.34 & \validwsr{98.70$\pm$0.42} \\
& InceptionV3 & 92.30$\pm$0.33 & 0.10$\pm$0.14 & 91.81$\pm$0.39 & \invalidwsr{0.20$\pm$0.28} & 90.33$\pm$0.13 & 94.50$\pm$4.95 & 94.52$\pm$0.39 & \validwsr{99.80$\pm$0.28} \\
\hline
\multirow{3}{*}{F-MNIST}
& MobileNetV2 & 82.41$\pm$0.34 & 79.10$\pm$0.42 & 80.92$\pm$0.33 & \invalidwsr{4.70$\pm$0.42} & 81.53$\pm$0.31 & 100.00$\pm$0.00 & 87.09$\pm$0.33 & \validwsr{99.70$\pm$0.42} \\
& EffNetV2 & 92.98$\pm$0.33 & 54.80$\pm$0.28 & 92.08$\pm$0.37 & \invalidwsr{33.00$\pm$0.28} & 91.52$\pm$0.02 & 99.80$\pm$0.00 & 90.10$\pm$0.38 & \validwsr{99.90$\pm$0.14} \\
& InceptionV3 & 91.40$\pm$0.36 & 99.80$\pm$0.28 & 90.12$\pm$0.37 & \invalidwsr{43.50$\pm$0.42} & 89.96$\pm$0.06 & 99.60$\pm$0.57 & 90.66$\pm$0.31 & \validwsr{99.80$\pm$0.28} \\
\hline
\end{tabular*}
\caption{Representation Entanglement ablation results. Pink marks WSR below $\tau=80\%$, and blue marks WSR at or above $\tau$.}
\label{tab:re-ablation}
\end{table*}

\begin{table*}[!t]
\centering
\small
\setlength{\tabcolsep}{2.5pt}
\begin{tabular*}{\textwidth}{@{\extracolsep{\fill}}llcccccc@{}}
\hline
Dataset & Architecture & \makecell[c]{Cosine\\(w/o RE)} & \makecell[c]{Cosine\\(RE)} & \makecell[c]{$\mathrm{MMD}^2$\\(w/o RE)} & \makecell[c]{$\mathrm{MMD}^2$\\(RE)} & \makecell[c]{PCA affinity\\(w/o RE)} & \makecell[c]{PCA affinity\\(RE)} \\
\hline
\multirow{3}{*}{CIFAR-10}
& MobileNetV2 & 0.4830 & 0.8856 & 0.2514 & 0.1310 & 0.0285 & 0.0364 \\
& EfficientNetV2 & 0.6812 & 0.9380 & 0.2933 & 0.0933 & 0.5176 & 0.5579 \\
& InceptionV3 & 0.6525 & 0.9613 & 0.2511 & 0.0589 & 0.3114 & 0.4364 \\
\hline
\multirow{3}{*}{GTSRB}
& MobileNetV2 & 0.5515 & 0.8857 & 0.2204 & 0.1733 & 0.0346 & 0.0351 \\
& EfficientNetV2 & 0.6609 & 0.9903 & 0.2122 & 0.0274 & 0.2820 & 0.3412 \\
& InceptionV3 & 0.4656 & 0.9936 & 0.5490 & 0.1777 & 0.1255 & 0.2952 \\
\hline
\multirow{3}{*}{SVHN}
& MobileNetV2 & 0.8663 & 0.9677 & 0.2958 & 0.2832 & 0.3593 & 0.4487 \\
& EfficientNetV2 & 0.7475 & 0.9965 & 0.3982 & 0.0376 & 0.4474 & 0.5119 \\
& InceptionV3 & 0.6340 & 0.9952 & 0.4158 & 0.1694 & 0.2955 & 0.4167 \\
\hline
\multirow{3}{*}{Fashion-MNIST}
& MobileNetV2 & 0.7709 & 0.9694 & 0.6147 & 0.8204 & 0.6220 & 0.6743 \\
& EfficientNetV2 & 0.6437 & 0.9806 & 0.4211 & 0.1154 & 0.3067 & 0.4344 \\
& InceptionV3 & 0.7709 & 0.8816 & 0.5737 & 0.3188 & 0.5033 & 0.5258 \\
\hline
\end{tabular*}
\caption{Representation distribution measurements with and without RE across all $12$ classification settings.}
\label{tab:re-distribution}
\end{table*}

\subsection{Ablation Study of Correction}
\label{app:ex_correction}
We examine whether the auxiliary correction is necessary by comparing EROW with a variant that removes the correction across all $12$ classification settings. As reported in Table~\ref{tab:correction-ablation}, without the correction only $4/12$ settings reach $\tau=80\%$, whereas with the correction EROW achieves verifiable embedding in all $12$ settings.

\begin{table*}[!t]
\centering
\small
\setlength{\tabcolsep}{3pt}
\begin{tabular*}{\textwidth}{@{\extracolsep{\fill}}llcccc@{}}
\hline
\multirow{2}{*}{Dataset} &
\multirow{2}{*}{Architecture} &
\multicolumn{2}{c}{Without correction} &
\multicolumn{2}{c}{EROW} \\
\cline{3-4}\cline{5-6}
& & ACC (\%) & WSR (\%) & ACC (\%) & WSR (\%) \\
\hline
\multirow{3}{*}{CIFAR-10}
& MobileNetV2 & 85.85$\pm$0.32 & \invalidwsr{5.90$\pm$0.42} & 85.41$\pm$0.12 & \validwsr{100.00$\pm$0.00} \\
& EfficientNetV2 & 68.90$\pm$0.35 & \invalidwsr{36.10$\pm$0.42} & 69.62$\pm$0.15 & \validwsr{99.40$\pm$0.00} \\
& InceptionV3 & 81.65$\pm$0.37 & \validwsr{93.90$\pm$0.42} & 80.90$\pm$0.90 & \validwsr{88.20$\pm$6.79} \\
\hline
\multirow{3}{*}{GTSRB}
& MobileNetV2 & 93.61$\pm$0.34 & \invalidwsr{41.80$\pm$0.28} & 94.18$\pm$0.01 & \validwsr{100.00$\pm$0.00} \\
& EfficientNetV2 & 74.88$\pm$0.37 & \invalidwsr{47.83$\pm$0.32} & 93.49$\pm$0.04 & \validwsr{91.41$\pm$0.00} \\
& InceptionV3 & 93.50$\pm$0.36 & \invalidwsr{67.75$\pm$0.36} & 93.57$\pm$0.02 & \validwsr{98.99$\pm$1.43} \\
\hline
\multirow{3}{*}{SVHN}
& MobileNetV2 & 94.10$\pm$0.37 & \invalidwsr{37.10$\pm$0.42} & 92.34$\pm$0.13 & \validwsr{99.25$\pm$0.07} \\
& EfficientNetV2 & 92.74$\pm$0.37 & \invalidwsr{53.75$\pm$0.35} & 90.23$\pm$0.10 & \validwsr{98.60$\pm$0.00} \\
& InceptionV3 & 95.07$\pm$0.34 & \invalidwsr{54.10$\pm$0.42} & 90.33$\pm$0.13 & \validwsr{94.50$\pm$4.95} \\
\hline
\multirow{3}{*}{Fashion-MNIST}
& MobileNetV2 & 81.92$\pm$0.33 & \validwsr{95.90$\pm$0.42} & 81.53$\pm$0.31 & \validwsr{100.00$\pm$0.00} \\
& EfficientNetV2 & 92.80$\pm$0.40 & \validwsr{95.70$\pm$0.42} & 91.52$\pm$0.02 & \validwsr{99.80$\pm$0.00} \\
& InceptionV3 & 91.63$\pm$0.37 & \validwsr{95.95$\pm$0.35} & 89.96$\pm$0.06 & \validwsr{99.60$\pm$0.57} \\
\hline
\end{tabular*}
\caption{Embedded performance with and without the EROW correction. Pink marks WSR below $\tau=80\%$, and blue marks WSR at or above $\tau$.}
\label{tab:correction-ablation}
\end{table*}

\subsection{False-Positive Rate and Watermark Key Sensitivity}
\label{app:fpr-and-keys}
\paragraph{False-positive and FWSR evaluation.}
For classification, across all $12$ settings EROW achieves False Watermark Success Rate (FWSR) below $10\%$, consistent with THEMIS~\cite{themis}. For language models, where there is no fixed-label-space restriction, Table~\ref{tab:lm-cross-fpr} reports cross-model FPR when testing the watermark set constructed for one model on a non-watermarked model of the other family. Cross-model FPR remains between $0.0\%$ and $2.0\%$.

\paragraph{Sensitivity to watermark keys.}
Tables~\ref{tab:key-sens-cls} and \ref{tab:key-sens-lm} report sensitivity across three target-label choices for classification and three trigger--target pair sets for language models. EROW maintains high WSR across all tested keys in language models and $11/12$ classification settings; the main exception is Fashion-MNIST/MobileNetV2, where WSR varies substantially across target labels ($66.67\pm57.74\%$), likely due to the simple correction structure used for MobileNetV2.

\begin{table}[!htbp]
\centering
\small
\setlength{\tabcolsep}{2pt}
\begin{tabular*}{\columnwidth}{@{\extracolsep{\fill}}lcc@{}}
\hline
Watermark set & \makecell[c]{Non-watermarked\\Qwen2.5 FPR (\%)} & \makecell[c]{Non-watermarked\\Gemma~3 FPR (\%)} \\
\hline
Qwen2.5 watermark & 3.0 & 0.0 \\
Gemma~3 watermark & 2.0 & 0.0 \\
\hline
\end{tabular*}
\caption{Cross-model false-positive rate (FPR) on non-watermarked language models.}
\label{tab:lm-cross-fpr}
\end{table}

\begin{table}[!htbp]
\centering
\small
\setlength{\tabcolsep}{2pt}
\begin{tabular*}{\columnwidth}{@{\extracolsep{\fill}}llcc@{}}
\hline
Dataset & Architecture & ACC (\%) & WSR (\%) \\
\hline
\multirow{3}{*}{CIFAR-10}
& MobileNetV2 & 89.91$\pm$0.41 & 99.87$\pm$0.12 \\
& EfficientNetV2 & 94.18$\pm$0.40 & 98.70$\pm$0.90 \\
& InceptionV3 & 78.51$\pm$0.85 & 91.93$\pm$4.10 \\
\hline
\multirow{3}{*}{GTSRB}
& MobileNetV2 & 77.60$\pm$0.23 & 97.78$\pm$1.69 \\
& EfficientNetV2 & 75.04$\pm$0.46 & 94.66$\pm$2.66 \\
& InceptionV3 & 93.65$\pm$0.40 & 97.22$\pm$0.83 \\
\hline
\multirow{3}{*}{SVHN}
& MobileNetV2 & 95.57$\pm$1.44 & 99.67$\pm$0.42 \\
& EfficientNetV2 & 96.14$\pm$1.39 & 96.61$\pm$3.85 \\
& InceptionV3 & 90.64$\pm$1.50 & 97.60$\pm$0.92 \\
\hline
\multirow{3}{*}{Fashion-MNIST}
& MobileNetV2 & 80.21$\pm$2.18 & 66.67$\pm$57.74 \\
& EfficientNetV2 & 97.83$\pm$0.40 & 100.00$\pm$0.00 \\
& InceptionV3 & 90.55$\pm$0.21 & 99.93$\pm$0.12 \\
\hline
\end{tabular*}
\caption{Classification watermark key sensitivity across three target-label choices.}
\label{tab:key-sens-cls}
\end{table}

\begin{table}[!htbp]
\centering
\small
\setlength{\tabcolsep}{2pt}
\begin{tabular*}{\columnwidth}{@{\extracolsep{\fill}}lcc@{}}
\hline
Model & PPL & WSR (\%) \\
\hline
Qwen2.5 & 29.35$\pm$1.27 & 98.61$\pm$1.15 \\
Gemma~3 & 122.59$\pm$1.13 & 97.33$\pm$1.15 \\
\hline
\end{tabular*}
\caption{Language-model watermark key sensitivity across three trigger--target pair sets.}
\label{tab:key-sens-lm}
\end{table}

\subsection{Larger Language-Model Scaling and Practical Limitations}
\label{app:lm-scaling}
Table~\ref{tab:lm-scaling} reports perplexity and watermark success on the two larger Qwen3 models. After head refitting, mean WSR remains above the $80\%$ verification threshold only on Qwen3-4B.

\begin{table}[!htbp]
\centering
\small
\setlength{\tabcolsep}{2pt}
\begin{tabular*}{\columnwidth}{@{\extracolsep{\fill}}llcc@{}}
\hline
Model & Stage & PPL & WSR (\%) \\
\hline
\multirow{2}{*}{Qwen3-1.7B}&Embedded & 32.33$\pm$0.23 & 98.67$\pm$1.15 \\
&After refitting & 32.88$\pm$0.21 & 79.33$\pm$12.86 \\
\hline
\multirow{2}{*}{Qwen3-4B}&Embedded & 35.35$\pm$0.00 & 96.00$\pm$0.00 \\
&After refitting & 35.07$\pm$0.00 & 82.00$\pm$0.00 \\
\hline
\end{tabular*}
\caption{EROW results on the larger Qwen3 models.}
\label{tab:lm-scaling}
\end{table}

Regarding practical limitations, PPL degradation in language models does not reflect a robustness--utility trade-off, but rather stems from solving the closed-form watermark objective using only a small clean-domain set ($64$ sequences), which cannot fully preserve perplexity across the entire text distribution. Furthermore, as noted in Section~\ref{app:centroid_semantic}, EROW relies on editable internal layers whose representations already exhibit sufficient class-centroid or logit-aligned discriminability, and folding requires an algebraically composable structure (whereas nonlinear layers such as InceptionV3 require retaining the correction operator).

\subsection{Parameter Sensitivity}
\label{app:param-sens}
\begin{figure}[!htbp]
\centering
\subfloat[Correction scale $\gamma$]{\includegraphics[width=0.485\columnwidth]{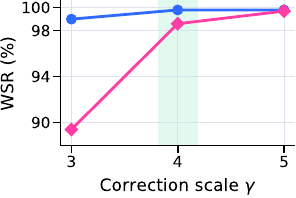}}
\hfill
\subfloat[Ridge coefficient $\lambda_r$]{\includegraphics[width=0.485\columnwidth]{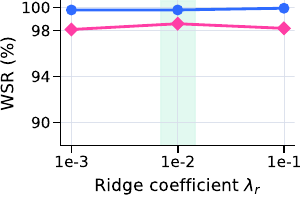}}\\
\includegraphics[width=0.72\columnwidth]{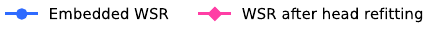}
\caption{Single-pass parameter sensitivity in embedded WSR and WSR after head refitting. Green shading marks $\gamma=4$ and $\lambda_r=0.01$.}
\label{fig:parameter-sensitivity}
\end{figure}

We vary the correction scale $\gamma$ (fixing $\lambda_r=0.01$) and ridge coefficient $\lambda_r$ (fixing $\gamma=4$) on CIFAR-10/MobileNetV2 (Table~\ref{tab:parameter-sensitivity} and Figure~\ref{fig:parameter-sensitivity}). Embedded WSR stays between $99.00\%$ and $99.95\%$, and WSR after refitting stays between $89.40\%$ and $99.70\%$.

\begin{table}[!htbp]
\centering
\small
\setlength{\tabcolsep}{0.6pt}
\begin{tabular*}{\columnwidth}{@{\extracolsep{\fill}}llcccc@{}}
\hline
\multirow{2}{*}{Param.} & \multirow{2}{*}{Val.} &
\multicolumn{2}{c}{Embedded} & \multicolumn{2}{c}{Refitted} \\
\cline{3-4}\cline{5-6}
& & ACC(\%) & WSR(\%) & ACC(\%) & WSR(\%) \\
\hline
\multirow{3}{*}{$\gamma$} & 3 & 80.77$\pm$0.34 & 99.00$\pm$0.28 & 85.38 & 89.40$\pm$0.28 \\
& 4 & 85.10$\pm$0.33 & 99.80$\pm$0.28 & 85.60 & 98.60$\pm$0.28 \\
& 5 & 85.60$\pm$0.40 & 99.80$\pm$0.28 & 85.32 & 99.70$\pm$0.42 \\
\multirow{3}{*}{$\lambda_r$} & 0.001 & 85.54$\pm$0.31 & 99.80$\pm$0.28 & 85.59 & 98.10$\pm$0.42 \\
& 0.010 & 85.11$\pm$0.30 & 99.80$\pm$0.28 & 85.60 & 98.60$\pm$0.28 \\
& 0.100 & 85.58$\pm$0.36 & 99.95$\pm$0.07 & 85.25 & 98.20$\pm$0.28 \\
\hline
\end{tabular*}
\caption{Parameter sensitivity for EROW on CIFAR-10/MobileNetV2 ($\gamma=4$, $\lambda_r=0.01$ defaults).}
\label{tab:parameter-sensitivity}
\end{table}

\subsection{Sample Efficiency}
\label{app:sample-eff}
\begin{figure}[!htbp]
\centering
\subfloat[Watermark samples]{\includegraphics[width=0.485\columnwidth]{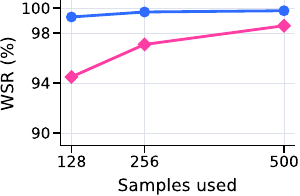}\label{subfig:sample-watermark}}
\hfill
\subfloat[Domain samples]{\includegraphics[width=0.485\columnwidth]{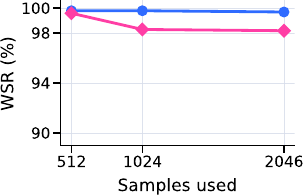}\label{subfig:sample-domain}}\\
\includegraphics[width=0.72\columnwidth]{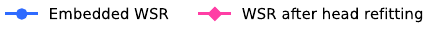}
\caption{EROW sample-efficiency results on CIFAR-10/MobileNetV2.}
\label{fig:sample-efficiency}
\end{figure}

Table~\ref{tab:sample-efficiency} and Figure~\ref{fig:sample-efficiency} evaluate sensitivity to watermark- and domain-sample budgets on CIFAR-10/MobileNetV2. With only $128$ watermark samples, EROW achieves $99.30\%$ embedded WSR and $94.50\%$ post-refitting WSR; across $512$--$2{,}046$ domain samples, post-refitting WSR stays between $98.20\%$ and $99.60\%$.

\begin{table}[!htbp]
\centering
\small
\setlength{\tabcolsep}{0.6pt}
\begin{tabular*}{\columnwidth}{@{\extracolsep{\fill}}llcccc@{}}
\hline
\multirow{2}{*}{Type} & \multirow{2}{*}{Count} &
\multicolumn{2}{c}{Embedded} & \multicolumn{2}{c}{Refitted} \\
\cline{3-4}\cline{5-6}
& & ACC(\%) & WSR(\%) & ACC(\%) & WSR(\%) \\
\hline
\multirow{3}{*}{WM} & 128 & 85.77$\pm$0.35 & 99.30$\pm$0.42 & 85.75$\pm$0.35 & 94.50$\pm$0.42 \\
& 256 & 85.30$\pm$0.33 & 99.70$\pm$0.42 & 85.40$\pm$0.28 & 97.10$\pm$0.42 \\
& 500 & 85.58$\pm$0.37 & 99.80$\pm$0.28 & 85.80$\pm$0.28 & 98.60$\pm$0.28 \\
\hline
\multirow{3}{*}{Domain} & 512 & 84.35$\pm$0.33 & 99.80$\pm$0.28 & 83.80$\pm$0.28 & 99.60$\pm$0.28 \\
& 1,024 & 84.79$\pm$0.33 & 99.80$\pm$0.28 & 85.50$\pm$0.42 & 98.30$\pm$0.42 \\
& 2,046 & 85.60$\pm$0.39 & 99.70$\pm$0.42 & 85.40$\pm$0.28 & 98.20$\pm$0.28 \\
\hline
\end{tabular*}
\caption{Sample-efficiency results for EROW on CIFAR-10/MobileNetV2.}
\label{tab:sample-efficiency}
\end{table}

\end{document}